%% file: arxiv.tex
\AddToHook{package/pvldb/after}{%
  \RequirePackage{placeins}
  \renewcommand{\vldbtopmatter}{\pagestyle{plain}}}

\AddToHook{env/document/end}{%
  \balance\null\clearpage\nobalance
  \input{experiments-supplement.tex}}

\documentclass[sigconf, nonacm]{acmart}
\usepackage{pvldb}
\usepackage{algorithm,algpseudocode}
\usepackage{tikz,subcaption}

\input{figures/inference-panels}
\renewcommand\vldbdoi{XX.XX/XXX.XX}
\renewcommand\vldbpages{XXX-XXX}
\newcommand{\pb}{\textsc{PartBound}}
\newcommand{\norm}[2]{\lVert #1\rVert_{#2}}
\begin{document}
\title{PartBound: Optimizing Shared Partitions for Cardinality Bounds}
\InputIfFileExists{authors.tex}{}{C
  \author{Author information pending}
  \affiliation{\institution{Research draft}\city{TBD}\country{TBD}}}
\begin{abstract}
Degree sequences are widely used in pessimistic cardinality estimation. Sorted degree sequences capture skew but discard key identities. When frequent keys differ across relations, bounds based on these sequences can be loose.
We introduce \pb{}, a pessimistic cardinality estimator for multiway equijoins with selection predicates. \pb{} partitions each join-key domain across relations and stores per-group summaries of filtered and unfiltered frequencies. It chooses partitions by minimizing two sources of slack in local join bounds: the misalignment of degree profiles and the use of group maxima for additional join columns. We characterize when these losses vanish, prove that optimal shared partitioning is NP-hard, and develop a greedy algorithm with a computable bound on its optimality gap. At query time, \pb{} combines group summaries without accessing base relations.

Experiments show that reassigning keys substantially changes bound tightness even when singleton keys and group sizes remain fixed. Across 16,296 join subplans, \pb{} never underestimated, and its median estimate-to-truth ratio ranged from 1.08 to 1.37 across four workloads.
\end{abstract}
\maketitle
\vldbtopmatter
\input{sections/01-introduction}
\input{sections/02-background}
\input{sections/03-partition-loss}
\input{sections/04-optimization}
\input{sections/05-inference}
\input{sections/06-evaluation}
\input{sections/07-related-work}
\input{sections/08-conclusion}
\clearpage
\bibliographystyle{ACM-Reference-Format}
\bibliography{references,related,foundations}
\end{document}

%% file: experiments-supplement.tex
  \newcommand{\suppcite}[1]{~\cite{#1}}

\appendix
\setcounter{table}{0}
\setcounter{figure}{0}

\twocolumn[{%
  \pdfbookmark[1]{Supplementary Material}{supplement}%
  \raggedright\fontsize{14pt}{16pt}\selectfont\bfseries Supplementary Material\rule[-.6em]{0pt}{.6em}\par
}]

\input{supplement/A-partition-optimization}
\FloatBarrier
\input{supplement/B-inference}
\FloatBarrier
\input{supplement/C-additional-results}
\FloatBarrier
\input{supplement/D-fixed-synopsis}

%% file: supplement/A-partition-optimization.tex
\section{Partition Optimization}
We follow Sections~3 and~4 of the paper and measure optimality gaps in the partition score $C$.
\subsection{Identical Degree Profiles}
Frequency thresholds cannot separate identical profiles, so the greedy algorithm weights each profile by its multiplicity. Even without the threshold restriction, some optimum keeps identical profiles together.

\noindent\textbf{Lemma (profile compression).} For every $K\ge1$ and $\lambda\ge0$, there is a partition attaining the minimum score $C_K^*$ that assigns all keys with identical profiles to the same group.
\begin{proof}
Suppose an optimum divides copies of one profile between two groups. Keep the peak weights of both groups fixed. If $z$ of the copies are in the first group, the contribution of columns $i,j$ there is
\[
 W_{ij}(G)\sqrt{(A+az)(B+bz)},
\]
where $A,B$ are the sums of squared normalized frequencies of the other keys and $a,b$ the squared normalized frequencies of one copy. This function is concave in $z$. If there are $t$ copies across the two groups, the second group's cost is likewise concave in $t-z$. Summing over pairs and both groups gives a concave function on $[0,t]$. At least one endpoint costs no more than the current allocation. Both endpoints are feasible: they put all $t$ copies in one of the two groups.

The receiving group already contained that profile, so none of its peaks increases. Peaks in the other group can only decrease. Recompute the weights and discard empty groups. Repeat until each profile lies in one group.
\end{proof}

\subsection{Proof of Theorem 2: Two Groups}
\noindent\textbf{Theorem 2 (two groups).} Fix a nonnegative rational $\lambda$. Given a binary degree matrix with one or two ones per column and a rational threshold $T$, deciding whether a partition $\mathcal P$ exists with $|\mathcal P|\le2$ and $C(\mathcal P)\le T$ is NP-complete. The number of columns is part of the input; distinct columns may have identical degrees.
\begin{proof}
We reduce from Max-Cut\suppcite{maxcut} on unweighted simple graphs, using one key per vertex.

Let $H$ be a graph on $r\ge2$ vertices, and let $q$ be the required number of crossing edges, $0\le q\le |E(H)|$. Add $r$ isolated vertices and take the complement $\mathcal G$ of this enlarged graph. Write $n=2r$ and $h=|E(\mathcal G)|$. Any cut of $H$ can be padded to a bisection. A bisection cutting $b$ original edges cuts $r^2-b$ edges in $\mathcal G$. Thus we seek a bisection of $\mathcal G$ cutting at most $c_0=r^2-q$ edges, with $0\le c_0\le h$.

\emph{Equalizing normalized squared mass.} Let $D_0=100n(h+1)$. For each edge of $\mathcal G$, add two columns supported on its endpoints. For each vertex $v$, add $D_0-\deg_{\mathcal G}(v)$ columns supported only on $v$. Thus $m=nD_0$. Consider a group $G$ of $s$ vertices incident to $c$ crossing edges and put $p=sD_0$. If $G$ contains $a$ internal edges, it has $p-2a-c$ private columns. Adding the $2a$ internal and $2c$ crossing columns gives $p+c$ columns with nonzero mass in $G$. Each such column has $v_i(G)=1$ and $u_i(G)=1$, except that crossing columns have $u_i(G)=1/\sqrt{2}$. Hence
\[
 \sum_i u_i(G)=p+(\sqrt{2}-1)c,\qquad \sum_i u_i(G)^2=p.
\]
Writing $\alpha=\sqrt{2}-1$ and $\beta=\lambda/(m-2)$, the exact group cost, including an empty side, is
\[
 f(p,c)=\tfrac12[(p+\alpha c)^2-p][1+\beta(p+c-2)].
\]
\emph{Forcing a bisection.} Put $P=rD_0$ and $A=1+3\beta(P-1)$. The balanced cost $B(c)=2f(P,c)$ increases by more than $2\alpha P>1$ per additional crossing edge. For any nonempty side, $f(p,c)\ge f(p,0)$. An unbalanced cut has $p=P\pm d$ on its two sides, with $|d|\ge D_0$. Direct expansion gives
\[
 f(P+d,0)+f(P-d,0)-B(0)=Ad^2.
\]
On the other hand, since $h\le P$ and $\alpha<1$,
\begin{align*}
 B(h)-B(0)&\le 3Ph[1+2\beta(P-1)]+\beta hP(P-1)\\
 &\le3PhA<AD_0^2-1.
\end{align*}
Thus $T=\lceil B(c_0)\rceil$ accepts exactly the bisections with $c\le c_0$. No unbalanced cut or one-group solution qualifies. The matrix has $O(n^5)$ entries. For any input in the restricted family, $u_i(G)\in\{0,1/\sqrt2,1\}$ and $v_i(G)\in\{0,1\}$. The score lies in $\mathbb Q(\sqrt2)$ with polynomial bit length. Clearing denominators, checking signs and squaring integers suffices for verification. Binary search up to $\lceil(1+\lambda)\binom m2\rceil$ computes the reduction's ceiling exactly.
\end{proof}
The reduction does not imply hardness for fixed schema width or membership in NP for general sums of radicals.

\subsection{Proof of Proposition 2: Strict Progress}
A threshold splits $G$ into $G_L$ and $G_R$, with gain $\Delta=C(G)-C(G_L)-C(G_R)$. The distribution $p_i^G$ assigns each key in $G$ probability proportional to its squared frequency in column $i$.

\noindent\textbf{Proposition 2 (strict progress).} In exact arithmetic, $G$ admits a threshold with $\Delta>0$ if and only if $C(G)>\sum_{x\in G}C(\{x\})$.
\begin{proof}
Fix a threshold and a pair $i,j$ with positive mass in $G$. Let $G_L$ denote the keys at or below this threshold. For this pair, let $b_i$ and $b_j$ be the probabilities of $G_L$ under $p_i^G$ and $p_j^G$. Let $\delta_{ij}$ be the squared Hellinger distance between $(b_i,1-b_i)$ and $(b_j,1-b_j)$. Substituting $u_i(G_L)=u_i(G)\sqrt{b_i}$ and the analogous expressions for the other masses gives the pair's gain:
\begin{align*}
 &W_{ij}(G)u_i(G)u_j(G)\delta_{ij}\\
 &\quad+\sum_{A\in\{G_L,G_R\}}u_i(A)u_j(A)\big[W_{ij}(G)-W_{ij}(A)\big].
\end{align*}
Both terms are nonnegative: the first is a weighted squared distance, and the second uses the fact that no child peak exceeds its parent peak. Pairs with zero mass in either column contribute zero. If every cut has zero gain, the two distributions assign equal mass to every threshold set of $d_i$. Differencing consecutive thresholds gives equal mass on every level set of $d_i$. Since $p_i^G$ is constant on each such set,
\[
 \sum_{x\in G}(p_i^G(x)-p_j^G(x))p_i^G(x)=0.
\]
Repeating for $d_j$ and subtracting gives $\sum_{x\in G}(p_i^G(x)-p_j^G(x))^2=0$. Hence the profiles lie on one ray. If $\lambda>0$ and the ray has three or more positive coordinates, unequal amplitudes would allow a cut lowering a third-column peak while retaining positive pair mass in the lower child. This contradicts zero gain. Theorem~1 now implies zero loss. Conversely, no refinement can beat the singleton score.
\end{proof}

\subsection{Optimal Partitioning for Two Columns}\label{sec:two}
Fix two columns $i,j$. For this problem $C_3=0$, and minimizing $C_2$ is equivalent to minimizing $U_{ij}$ in the main paper. If either column is zero, every partition is optimal. Otherwise let $A_G=\sum_{x\in G}d_i(x)^2$ and $B_G=\sum_{x\in G}d_j(x)^2$. The contribution of $G$ to $U_{ij}$ is $\sqrt{A_GB_G}$.

\paragraph{Ordering keys.} Discard keys with zero frequency in both columns; they can be assigned to any group afterwards. Sort the others by $d_i(x)/d_j(x)$, placing positive numerators over zero last. There is an optimal partition into intervals of this order. As in the binary-input partitioning results cited in Section~4.4 of the paper\suppcite{burshtein92,kurkoski14,sakai,he}, we can express this as a minimum impurity problem: the cost of a group with total squared mass $A_G+B_G$ is this mass times $\sqrt{z(1-z)}$, where $z=A_G/(A_G+B_G)$. We give a direct argument for our cost.

For positive frequencies, use $\sqrt{AB}=\min_{t>0}(A/t+tB)/2$. Fix an optimum and a minimizing $t$ for each group. At these fixed parameters the cost of placing key $x$ in a group is $d_j(x)^2(z_x/t+t)/2$, where $z_x=(d_i(x)/d_j(x))^2$. The multiplier $d_j(x)^2$ is independent of the group. Each group therefore defines a line in $z_x$, and each line is minimal on an interval. Assign each key to a minimizing line, resolving ties consistently for equal ratios. Reoptimizing the parameters cannot increase the cost. This proves the claim, allowing empty groups to be discarded.

To cover zeros, replace each pair of squared frequencies $(A,B)$ by $(A+\epsilon B,B+\epsilon A)$ for $0<\epsilon<1$. This preserves the order and ties. Both the interval and unrestricted optima are minima of finitely many continuous functions of $\epsilon$, so equality persists as $\epsilon$ tends to zero.

\paragraph{Dynamic programming.} Let $n_{\rm rat}$ be the number of distinct ratios. Number the ratio classes from 1 to $n_{\rm rat}$ and let $w(a,b)$ be the cost of grouping classes $a+1,\ldots,b$ together. Prefix sums of the squared frequencies give both masses in constant time. Let $F(k,b)$ be the minimum cost for the first $b$ classes using exactly $k$ intervals. Set $F(0,0)=0$ and infeasible states to infinity. For $1\le k\le b\le n_{\rm rat}$,
\[
 F(k,b)=\min_{k-1\le a<b}\{F(k-1,a)+w(a,b)\}.
\]
Splitting an interval cannot increase its cost by Cauchy--Schwarz. Hence $F(\min\{K,n_{\rm rat}\},n_{\rm rat})$ is optimal under the budget. For an empty input the cost is zero.

\paragraph{Monotone search.} For $a<b<c<e$ the interval costs satisfy the Monge inequality
\[
 w(a,c)+w(b,e)\le w(a,e)+w(b,c).
\]
To see this, let $P,M,S$ be the pairs of squared masses in the consecutive blocks $(a,b],(b,c],(c,e]$, respectively. Write $P=(A_P,B_P)$. For positive masses, the directional derivative of $\sqrt{AB}$ along $P$ is $(A_P/z+B_Pz)/2$, where $z=\sqrt{A/B}$. This derivative is nondecreasing for $z\ge\sqrt{A_P/B_P}$. At both $M+tP$ and $M+S+tP$, $0\le t\le1$, the ratio lies in this range, and adding $S$ can only increase it by the ordering of the blocks. Integrating proves the claim; perturbation covers zeros.

Adding $F(k-1,a)$ to each candidate row preserves this inequality. Thus the leftmost minimizing cut is nondecreasing in $b$. A divide-and-conquer search\suppcite{aggarwal87} evaluates the middle endpoint first and uses its cut to restrict the search on either side. After sorting, this takes $O(Kn_{\rm rat}\log(2n_{\rm rat}))$ candidate comparisons. This count excludes the bit cost of comparing sums of radicals, for which we use exact equality checks and interval refinement.

\subsection{Weighted Lower Bound on STATS}
Table~\ref{tab:mixed} shows that the weighted relaxation improves most on the singleton bound $J$ at the smallest tested budget. At $K=4$, it closes 7.18\% of the gap between the greedy score and $J$ on the STATS user domain and 4.41\% on the post domain. At $K=256$, it closes less than 0.01\% on either domain. We compute these certificates offline, outside construction and inference.

For $L=L_K^{\rm mix}>J$, subtracting the singleton score gives a bound on the ratio of partitioning losses:
\[
 \frac{C(\widehat{\mathcal P})-J}{C_K^*-J}\le\frac{C(\widehat{\mathcal P})-J}{L-J}.
\]
When $L=J$, the score ratio may be close to one without giving any such guarantee on the remaining loss.

For the weighted pair problem, scale both normalized coordinates by $\sqrt{w_{ij}(x)}$. The order of the ratios is unchanged. For $n=|D|>0$ keys and at most $n_{\max}$ distinct ratios per pair, the certificate takes $O(m^2(n\log(2n)+Kn_{\max}\log(2n_{\max})))$ comparisons, excluding bit costs. Precomputing the sum of normalized frequencies $\sum_k h_k(x)$ over columns for each key gives each weight in constant time.

Positive weights preserve proportionality. Thus the weighted bound equals the singleton score if and only if each pair has at most $K$ nonzero profile rays. For example, with $K=1$ the profiles $(1,1,1)$ and $(10,10,10)$ attain this equality even though the peak loss is positive for $\lambda>0$.

For greedy score $C>J$, the relaxation closes a fraction $(L-J)/(C-J)$ of the interval between the singleton and greedy scores.
\begin{table}[t]
\caption{STATS score ratios ($\lambda=3$). Compare the singleton reference $J$ with the weighted relaxation $L=L_K^{\rm mix}$. The $C/L$ entries are certified upper bounds rounded up.}\label{tab:mixed}
\centering
\begin{tabular*}{\linewidth}{@{\extracolsep{\fill}}lrrrr@{}}\toprule
 & \multicolumn{2}{c}{User} & \multicolumn{2}{c}{Post}\\
\cmidrule(lr){2-3}\cmidrule(lr){4-5}
$K$ & $C/J$ & $C/L$ & $C/J$ & $C/L$\\\midrule
4   & 1.55618 & 1.49644 & 3.04852 & 2.79595\\
16  & 1.11351 & 1.11216 & 1.65919 & 1.65340\\
64  & 1.02141 & 1.02139 & 1.25292 & 1.25281\\
256 & 1.00413 & 1.00413 & 1.08868 & 1.08868\\\bottomrule
\end{tabular*}
\end{table}
We use the same greedy partitions as in the STATS experiments. We clear rational denominators, compare radical sums exactly and enclose each normalized radical between consecutive multiples of $2^{-80}$. For $C/L$ we divide the upper endpoint of $C$ by the lower endpoint of $L$; we round the floating-point ratio $C/J$ upward. At $K=256$, $C$ is already close to the singleton bound $J$, so substituting $L$ for $J$ barely changes the ratio.

%% file: supplement/B-inference.tex
\section{Inference on Incidence Trees}
\subsection{Branch Summaries and Degree Budgets}
The rules below preserve the branch-summary inequalities of Section~5.2 of the paper, as required by Theorem~4.

For a branch count $F(x)$, each group triple $(s,\mu,q)$ bounds the sum, maximum and sum of squares of the counts, respectively. All three inequalities are preserved by taking coordinatewise minima and applying the caps $\mu\le s$ and $q\le s\mu$. We use the notation of Figure~2 of the paper.

\paragraph{Variable nodes.} Given $x$, matches from two branches combine independently. For incoming triples $(s_i,\mu_i,q_i)$ on a common group, the product of the branch counts has the bounds
\begin{align*}
 s&=\min\{s_1\mu_2,s_2\mu_1,\lfloor\sqrt{q_1q_2}\rfloor\},\\
 \mu&=\min\{s,\mu_1\mu_2\},\\
 q&=\min\{s\mu,q_1\mu_2^2,q_2\mu_1^2\}.
\end{align*}
The mass bound uses either peak or Cauchy--Schwarz. Applying the peak argument to squared counts gives the second moment. We combine more than two inputs successively in input order, reusing prefixes and suffixes. Parenthesization can affect tightness but not safety. At a variable root with $r\ge2$ incoming branches we also minimize the group mass over
\[
 \lfloor\sqrt{q_iq_j}\rfloor \prod_{k\notin\{i,j\}}\mu_k,\qquad 1\le i<j\le r.
\]
The floor precedes multiplication because the pair's inner product is integral.

\paragraph{Relation nodes.} Let $G\in\mathcal P_X$ and $H\in\mathcal P_Y$, where the subscripts identify the domain partitions used by $X$ and $Y$. A grid cell $c=(G,H)$ contains the rows of $B$ with $x\in G$ and $y\in H$. For each occupied cell we store the unfiltered row count, the maximum multiplicity of any one $X$ value and of any one $Y$ value, and row counts by value of each filter attribute.

For each filter attribute we sum the counts for qualifying values. Let $n_c$ be the minimum of these sums and the unfiltered row count. Let $p_c^X$ and $p_c^Y$ be the two stored maxima, each capped at $n_c$. They bound the number of selected rows in $c$ with a fixed $x$ or a fixed $y$, respectively.

For the branch entering $B$ at $Y$, let $F_Y(y)$ count the matches at $y$ and let $(s_H,\mu_H,q_H)$ summarize these counts on $H$. For $x\in G$, the contribution of cell $c$ to $F_{B\to X}(x)$ is
\[
 F_c(x)=\sum_{y\in H}B(x,y)F_Y(y).
\]
Its mass and peak are bounded by
\begin{align*}
 s_c&=\min\{n_c\mu_H,p_c^Y s_H\},\\
 \mu_c&=\min\{s_c,p_c^X\mu_H,\lfloor\sqrt{p_c^X p_c^Y q_H}\rfloor\}.
\end{align*}
The mass bound counts either all rows or at most $p_c^Y$ copies of each $y$. For a fixed $x$, the vector $(B(x,y))_{y\in H}$ has sum at most $p_c^X$ and maximum at most $p_c^Y$. Its squared norm is therefore at most $p_c^X p_c^Y$. Cauchy--Schwarz gives the last peak bound.

\paragraph{Sharing a degree budget across cells.} Summing $s_c$ and $\mu_c$ over the cells in row $G$ is safe but can spend the same key's degree repeatedly. Let $(s_G^B,\mu_G^B,q_G^B)$ bound the selected marginal frequency $\sum_y B(x,y)$ on $G$. For fixed $x$, let $t_c$ count the selected rows with that key in cell $c$. At most $\mu_G^B$ such rows exist across all cells. The outgoing peak is thus also bounded by
\begin{equation}\label{supp:rowcap}
 \max_{0\le t_c\le p_c^X,\ \sum_c t_c\le\mu_G^B}
 \sum_{c=(G,H)}\mu_H t_c .
\end{equation}
Here and below, sums over cells for fixed $G$ range over that row. We allocate the budget in decreasing order of $\mu_H$: transferring available capacity to a larger weight cannot decrease the objective. Let $w_G$ be the largest incoming peak over occupied cells in the row. The outgoing count at $x$ is at most $w_G\sum_y B(x,y)$, so its mass and second moment are bounded by $w_G s_G^B$ and $w_G^2q_G^B$. We intersect these bounds with the cell sums and apply the caps from Section~5.2 of the main paper.

\paragraph{Relation roots.} When $B$ is the root, let $F_X(x)$ and $F_Y(y)$ denote the two incoming counts, with summaries indexed by $G$ and $H$, respectively. The join size is $\sum_{x,y}F_X(x)B(x,y)F_Y(y)$. Bounding both branches by their peaks, or retaining the mass of either branch, gives the cell bound
\begin{equation}\label{eq:cell}
 U_c=\min\{n_c\mu_G\mu_H,\ p_c^X s_G\mu_H,\ p_c^Y\mu_G s_H\}.
\end{equation}
Let $z_c=\sum_{x\in G,y\in H}F_X(x)B(x,y)$ be the contribution of the left branch before incorporating the right branch. The sum of $z_c$ over the row is bounded by the inner product of $F_X$ with the selected marginal of $B$ on $X$. Let $b_G$ be the mass bound obtained by combining their summaries at a variable node. The row contributes at most
\[
 \max_{z_c\ge0,\ \sum_c z_c\le b_G}\sum_{c=(G,H)}\min\{U_c,\mu_H z_c\}.
\]
The same greedy allocation applies with capacities $U_c/\mu_H$ for positive weights. Zero weights contribute nothing. The integer implementation rounds down each preceding cell's budget consumption, leaving a conservative residual budget. We cap the result by $b_G w_G$, sum over $G$, repeat with the two sides exchanged, and retain the smaller total.

\subsection{Pair and Full Grids}
\paragraph{Relations with more than two join columns.}\label{supp:pairwise}
For a relation $R$ with $a\ge3$ declared join columns, the default synopsis stores one grid for each of the $\binom a2$ column pairs. Each pair grid stores the cell statistics described above. Projection preserves repeated rows and excludes nulls only on the two projected columns. A null on an unused column must not discard a valid match. If $R$ contains $|R|$ rows and column $i$ has $K_i$ groups, the number of occupied pair cells is at most $\sum_{i<j}\min\{|R|,K_iK_j\}$, excluding filter statistics. This need not be smaller than a sparse full grid.

Let $I$ index the columns of $R$ participating in the query's joins. When $|I|=1$, the relation sends its selected column summary. Otherwise, to summarize the branch at column $i\in I$, choose a second column $j\in I\setminus\{i\}$. For each incoming column $\ell$, let $F_\ell$ be its branch count and $M_\ell$ the largest of its group peak bounds. We retain $F_j$ and bound all other incoming counts by their peaks. Define $\gamma_{ij}=\prod_{\ell\in I\setminus\{i,j\}}M_\ell$, with an empty product equal to one.

Write $R_{ij}(x,y)$ for the multiplicity of $(x,y)$ after local selection and projection onto $i,j$. Let $\mathcal R$ be the bag of selected rows with non-null keys on all active columns, and $t_\ell$ the value of column $\ell$ in row $t$. For a fixed outgoing value $x$,
\[
 \sum_{t\in\mathcal R:\,t_i=x}\ \prod_{\ell\in I\setminus\{i\}}F_\ell(t_\ell)
 \le \gamma_{ij}\sum_y R_{ij}(x,y)F_j(y).
\]
The projection retains every eligible row occurrence and may include additional rows. If $(s,\mu,q)$ bounds the sum over $y$ before scaling, then $(\gamma_{ij}s,\gamma_{ij}\mu,\gamma_{ij}^2q)$ bounds the original summary. We take coordinatewise minima over $j$. At a relation root we similarly minimize the binary root bound times $\gamma_{ij}$ over all active pairs. We never join a relation's projections.

\paragraph{Information loss.} Pair grids cannot distinguish all higher-order dependencies. Consider two relations on three binary columns, one containing the four even-parity triples and the other the four odd-parity triples, each once. They have identical pair projections. With no filter attributes, attach to each column a leaf with frequencies $(t,1)$ for values $(0,1)$, where $t\ge1$ is an integer. The respective counts are $t^3+3t$ and $3t^2+1$. An estimator using only these marginals must cover the larger count on both inputs, so its overestimation factor on the odd input is at least $(t^3+3t)/(3t^2+1)=\Omega(t)$. A full grid with singleton groups distinguishes the inputs.

\paragraph{Full grids.} For comparison, a full grid records a cell for each occupied combination of groups across all declared columns. Cells differing only on unused axes remain disjoint bags, including rows with nulls on those axes. For a fixed cell and outgoing axis $i$, let $n$ bound its row count and $p_j$ the multiplicity of any one value on axis $j$. For each incoming axis $j\ne i$, let $(s_j,\mu_j,q_j)$ denote its summary in the cell's group. Write $W=\prod_{j\ne i}\mu_j$ and $W_{-j}=\prod_{\ell\notin\{i,j\}}\mu_\ell$ over active axes. The cell mass is at most $nW$ and $p_js_jW_{-j}$ for each $j\ne i$. Its peak is at most $p_iW$ and $\lfloor\sqrt{p_i p_j q_j}\rfloor W_{-j}$ by the binary argument. At a relation root use all incident axes in the mass rule and allocate along each axis with the other peaks' product as weight.

\subsection{Cost of Subplan Reuse}
Within a parent query, we share operations only if their operators and ordered inputs match, as do their tables, active columns, predicates and output variables where applicable. Repeated inputs remain distinct operands, so a self-join does not lose multiplicity. By induction in topological order, each shared operation receives the same inputs as in an independent evaluation. Reuse therefore changes neither tightness nor safety.

For a computation graph with nodes $V$, edges $E$, and operation costs $c_v$, scheduling and evaluation take $O(|V|+|E|+\sum_{v\in V}c_v)$ work after input preparation. Caching $M$ vectors of at most $K$ triples costs $O(KM)$ additional words.

%% file: supplement/C-additional-results.tex
\section{Additional Results}
For workload timing and per-query latency, we run one warmup pass and three timed passes per method on one logical CPU per process, shuffling the parent queries in each pass. We sum the estimation times of all join subplans in each pass and report the median of the three workload totals. For per-query latency, we take the median across passes for each parent, then the median across parents. Both measures include input preparation and inference with reuse where available, but exclude initialization, subplan enumeration and query execution.

For Table~3, we take the median planning time over four \texttt{EXPLAIN} calls per query and method. We subtract it from wall time to estimate execution time and add external estimation time to the reported planning time. We compare physical plans by their ordered operator trees, relation aliases and index names.

\paragraph{Parent-level errors.} A subplan estimate exceeds ten times the true count in 21 of 487 queries for \pb{} (4.3\%) and 236 for CorrBound-e (48.5\%). Table~\ref{tab:parent} counts each query at most once per error direction regardless of its number of subplans, which ranges from eight to 2,018 on JOB-Join. On STATS, \pb{}'s 19 such overestimates affect just six queries.
\begin{table}[t]
\caption{Parent queries with at least one subplan ratio below $0.1$ (left) or above $10$ (right) in each cell.}\label{tab:parent}
\centering\small\setlength{\tabcolsep}{1.0pt}
\begin{tabular*}{\linewidth}{@{\extracolsep{\fill}}lrrrr@{}}\toprule
Method & STATS & JOB-Light & JOB-Join & LDBC\\
Parents & 146 & 70 & 31 & 240\\\midrule
PostgreSQL & 81 / 28 & 30 / 1 & 16 / 1 & 38 / 15\\
DuckDB & 142 / 16 & 50 / 9 & 26 / 1 & 173 / 24\\
FactorJoin & 0 / 83 & 0 / 58 & 25 / 31 & 0 / 160\\
\midrule
SafeBound & 0 / 89 & 0 / 35 & 0 / 14 & 0 / 197\\
LpBound & 0 / 88 & 0 / 27 & 0 / 13 & 0 / 198\\
CorrBound-d & 0 / 61 & 0 / 13 & 0 / 7 & 0 / 179\\
CorrBound-e & 0 / 47 & 0 / 4 & 0 / 6 & 0 / 179\\
\pb{} & 0 / 6 & 0 / 4 & 0 / 0 & 0 / 11\\
\bottomrule
\end{tabular*}
\end{table}

\paragraph{Per-query latency.} Among the methods in Table~\ref{tab:parent-median}, \pb{} has the lowest median latency on STATS (9.41~ms) and JOB-Light (3.10~ms). Its median rises to 61.51~ms on LDBC and 1.78~s on JOB-Join, where it is within 2\% of LpBound's but more than three times SafeBound's.
\begin{table}[t]
\caption{Median time per query including all join subplans (ms).}\label{tab:parent-median}
\centering\small\setlength{\tabcolsep}{2pt}
\begin{tabular*}{\linewidth}{@{\extracolsep{\fill}}lrrrr@{}}\toprule
Method & STATS & JOB-Light & JOB-Join & LDBC\\\midrule
FactorJoin & 41.23 & 146.49 & 180.70 & 60.19\\
SafeBound & 40.60 & 20.91 & 555.48 & 40.71\\
LpBound & 368.91 & 131.11 & 1756.44 & 360.05\\
CorrBound-d & 474.74 & 255.25 & 1167.83 & 193.29\\
CorrBound-e & 489.33 & 323.82 & 1273.97 & 228.32\\
\pb{} & 9.41 & 3.10 & 1776.19 & 61.51\\
\bottomrule\end{tabular*}
\end{table}

\paragraph{Batch processing.} In the eight-thread measurements in Table~\ref{tab:batch}, parsing accounts for 69.9\% of mean batch time on STATS and 75.8\% on JOB-Light. An optimizer that supplies parsed queries can skip this step. On JOB-Join, inference accounts for 79.6\%; its median is 322~ms per parent and its 95th percentile is 3.92~s. We time parsing and preparation once per parent. Preparation maps filters to dictionary intervals and builds a shared computation graph. We take the median of three C++ kernel calls after warmup.
\begin{table}[t]
\caption{\pb{} per parent (ms, eight threads). The first three columns report means; P95 refers to inference only.}\label{tab:batch}
\centering\small\setlength{\tabcolsep}{2.3pt}
\begin{tabular*}{\linewidth}{@{\extracolsep{\fill}}lrrrr@{}}\toprule
Workload & Parsing & Preparation & Inference & P95\\\midrule
STATS & 10.85 & 0.56 & 4.10 & 23.75\\
JOB-Light & 3.80 & 0.26 & 0.95 & 0.69\\
JOB-Join & 209.30 & 23.15 & 904.61 & 3,917.21\\
\bottomrule
\end{tabular*}
\end{table}

\paragraph{Working memory.} The 32~MB budget limits file size. Loading the synopsis and accessing its pages in a fresh process at $K=1{,}024$ increased resident memory by 37.83~MB on STATS, 70.46~MB on JOB-Light and 37.91~MB on JOB-Join.

\paragraph{Matching storage.} \pb{} lowers both GM and the 95th percentile in all 103 matched comparisons. The smallest margins are 1.4\% for GM and 1.9\% for the 95th percentile, relative to \pb{}. We hold inference fixed and vary the assignment. For each workload and strategy, we choose the largest power of two from 16 to 4,096 whose file fits the cap, without using true counts. We test three hash seeds and reserve 10, 25, 50, 75 or 90\% of groups for heavy keys in Heavy + Range, breaking ties by ID. We then cap \pb{} at each competitor's actual file size. The three caps and the fixed-$K$ comparison in Table~4 of the paper yield 103 distinct configurations after deduplication.

\paragraph{Construction at scale.} Table~\ref{tab:build-scale} shows that partitioning takes 3.5\% of build time at full scale, while peak resident memory reaches 5,393~MiB. We form nested samples from prefixes of a single random permutation of JOB-Light movie IDs. Retaining all rows for the selected IDs across all six relations preserves each key's degree profile. We fix $K=1{,}024$ and $\lambda=3$.

\begin{table}[t]
\caption{JOB-Light construction on one logical CPU. Split includes profile compression and greedy search. Times are in seconds, peak RSS (including inputs) in MiB and file sizes in MB.}\label{tab:build-scale}
\centering\small\setlength{\tabcolsep}{1.5pt}
\begin{tabular*}{\linewidth}{@{\extracolsep{\fill}}rrrrrrr@{}}\toprule
IDs & Rows & Profiles & Split & Build & RSS & File\\\midrule
10,000 & 243,342 & 3,849 & 0.20 & 0.31 & 60 & 0.32\\
50,000 & 1,241,475 & 13,005 & 0.29 & 0.80 & 149 & 0.85\\
100,000 & 2,486,009 & 21,562 & 0.34 & 1.43 & 262 & 1.49\\
500,000 & 12,309,318 & 68,001 & 0.59 & 7.62 & 1,107 & 7.04\\
1,000,000 & 24,554,478 & 110,531 & 0.82 & 15.62 & 2,172 & 12.29\\
2,528,312 & 62,121,470 & 211,824 & 1.48 & 42.74 & 5,393 & 25.72\\\bottomrule
\end{tabular*}
\end{table}

Unlike Table~2, this experiment excludes data loading. On one logical CPU, we time construction from degree computation through serialization and verification. We shuffle sizes per pass and report medians of three runs after one warmup per size. At full scale, merging identical profiles reduces the search input by 91.6\%.

\begin{figure}[t]
\centering\includegraphics[width=.98\linewidth]{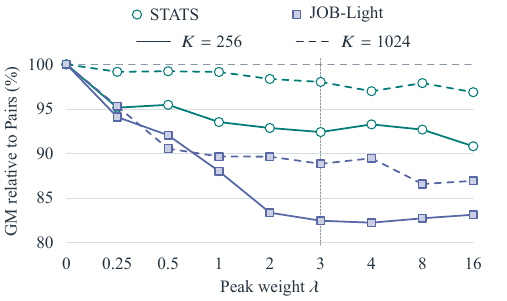}
\caption{Full-query GM relative to Pairs ($\lambda=0$) at the same group budget. The vertical line marks $\lambda=3$.}\label{fig:peak-weight}
\Description{Relative geometric mean error for nine peak weights on STATS and JOB-Light at two group budgets.}
\end{figure}

\paragraph{Peak weight.} Figure~\ref{fig:peak-weight} shows that the full-query GM at $\lambda=3$ is within 2.62\% of the minimum across nine weights. The largest gap occurs on JOB-Light at $K=1{,}024$, where $\lambda=8$ is best. On STATS, $\lambda=16$ is best at both budgets.
\FloatBarrier

%% file: supplement/D-fixed-synopsis.tex
\section{Irreducible Error under a Fixed Synopsis}\label{sec:witness}
At 1,024 groups, any guaranteed upper bound from the same synopsis retains at least 46.4\% of \pb{}'s total log error on 89 STATS stars and 49.7\% on the 70 full JOB-Light queries. Each query joins distinct tables on one variable.

For query $Q$ on $D$, let $N=|Q(D)|$ and let $U$ denote \pb{}'s bound. Write $U^*$ for the supremum of $|Q(D')|$ over databases $D'$ with the same synopsis as $D$. Any upper bound computed solely from that synopsis must cover every such $D'$, so
\[
 N\le W=\max\{N,|Q(D')|\}\le U^*\le U.
\]
We construct a separate witness $D'$ per query under the declared bag schema without additional dependencies.

\paragraph{Reassigning keys.} Within each class of identical unfiltered profiles, align the largest filtered counts across relations. Visit each filtered relation in turn. Among keys in the same group with equal raw degree in that relation, assign the largest filtered counts to the largest products of the other branches. Relabeling whole bags of rows preserves raw degrees, the partition and cell membership. Since the join key is not a filter attribute, this merely permutes counts within groups, preserving norms and peaks. For one witness per workload, the original and modified databases produced identical serialized synopses.

The fraction of total log error that inference cannot remove is at least $\sum_Q\log(W/N)/\sum_Q\log(U/N)$. The geometric means of $U/N$ and $W/N$ are 1.317 and 1.136 on STATS, and 2.488 and 1.574 on JOB-Light. Joint statistics on dependent columns could distinguish some witnesses. We access base rows to construct the witnesses, not to compute the bounds.

%% file: authors.tex
\settopmatter{authorsperrow=3}
\author{Chaowei He}
\authornote{These authors contributed equally to this work.}
\affiliation{\normalsize\institution{Soochow University}\city{Suzhou}\country{China}}
\email{cwhe@stu.suda.edu.cn}

\author{Fanxiang Meng}
\authornotemark[1]
\affiliation{\normalsize\institution{Soochow University}\city{Suzhou}\country{China}}
\email{fxmeng@stu.suda.edu.cn}

\author{Yuanjun Liu}
\affiliation{\normalsize\institution{Soochow University}\city{Suzhou}\country{China}}
\email{yjliu1@stu.suda.edu.cn}

\author{Weijie Shi}
\orcid{0009-0001-8405-2910}
\affiliation{%
\institution{Hong Kong University of Science and Technology}
\city{Hong Kong}
\country{China}}
\email{wshiah@connect.ust.hk}

\author{Qingzhi Ma}
\affiliation{\normalsize\institution{Huatai Securities}\city{Nanjing}\country{China}}
\email{maqingzhi@htsc.com}

\author{An Liu}
\authornote{Corresponding author.}
\affiliation{\normalsize\institution{Soochow University}\city{Suzhou}\country{China}}
\email{anliu@suda.edu.cn}

%% file: sections/01-introduction.tex
\section{Introduction}
Cardinality estimation is central to cost-based query optimization~\cite{systemr}. An optimizer uses the estimated sizes of intermediate joins to compare join orders and choose physical operators. Errors in these estimates can outweigh inaccuracies in the cost model itself~\cite{job15,job}. For example, an index nested-loop join that looks inexpensive for a small outer relation can become prohibitively expensive if the optimizer underestimates its size~\cite{cebench}.

Most estimators aim to predict the result size, whether by sampling~\cite{sampling}, combining sketches~\cite{sketch,ucisketch}, or learning from queries~\cite{mscn} or data~\cite{deepdb,neurocard}. Pessimistic cardinality estimation asks a different question: \emph{how large can the join be, given the available statistics?} The estimate must be an upper bound. The challenge is to make that bound tight enough to distinguish competing plans~\cite{pess,safe,lp}.

The answer depends on what the statistics preserve. Bounds based on relation sizes alone~\cite{agm} do not account for skew. Degree constraints~\cite{shannon,pess} and sorted degree sequences~\cite{dsb,safe} capture how often values occur. LpBound~\cite{lp}, for instance, uses $\ell_p$ norms of degree sequences~\cite{norm}. Yet even a complete sorted sequence omits the association between each key and its frequency. For a join, that association can matter more than skew itself.

\begin{figure}[t]
    \centering\includegraphics[width=.99\linewidth]{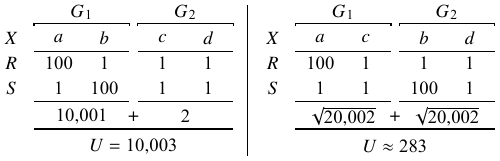}
    \caption{Two partitions of $R\Join S$. The rows give key frequencies; the terms below each group give its Cauchy bound. Separating $a$ and $b$ tightens the bound from 10,003 to about 283. The join size is 202.}\label{fig:alignment}
    \Description{R has frequency 100 at a and S at b. Every other frequency is one. Grouping a with b gives a Cauchy bound of 10,003. Grouping a with c and b with d gives about 283.}
\end{figure}

\paragraph{Example.} Consider $R(X)\Join S(X)$ on four keys $a,b,c,d$. Let $d_R(x)$ and $d_S(x)$ denote the frequencies of $x$ in the two relations. In Figure~\ref{fig:alignment}, $a$ occurs 100 times in $R$ and $b$ occurs 100 times in $S$. All other frequencies are one. The join size is $\sum_x d_R(x)d_S(x)=100+100+1+1=202$. Both sorted degree sequences are $(100,1,1,1)$. They also describe an instance in which $a$ occurs 100 times in \emph{both} relations. A bound based on those sequences alone must therefore allow $100^2+3=10{,}003$ tuples.

A shared partition lets us rule out some of these matches without storing a frequency for every key. For each group $G$, store the Euclidean norms of the two frequency vectors restricted to $G$. Applying the Cauchy--Schwarz join bound~\cite{norm} within each group and summing gives $|R\Join S|\leq \sum_G \norm{d_R|_G}{2}\,\norm{d_S|_G}{2}$. In the left partition of Figure~\ref{fig:alignment}, $a$ and $b$ share a group. The two terms are $10{,}001$ and 2, so the bound is no tighter than before. Exchanging $b$ and $c$ pairs $(100,1)$ with $(1,1)$ in each group, up to order. The bound falls to $2\sqrt{10{,}001\cdot 2}\approx 283$. Both partitions store four norms, and neither isolates a single key.

\paragraph{Choosing a shared partition.} The example suggests separating keys that are frequent in different relations. In a database, however, a key may be frequent in several columns and rare in others. Consider adding a third relation $T(X)$ to the example. If $c$ is frequent in $T$, the partition on the right puts the heavy keys of $R$ and $T$ together. With only two groups, no assignment can separate all three heavy keys. Optimizing each pair independently can yield incompatible partitions for the three-way join.

How should we spend a budget of $K$ groups across all columns of a domain? Existing estimators hash keys into common buckets~\cite{pess,ceg}, isolate keys with high join mass and partition the rest by range~\cite{cert}, or refine bins to reduce frequency variance~\cite{factor}. None of these rules measures how much a split tightens the bound. For example, if the frequencies in $R$ and $S$ are proportional within a group, its Cauchy bound is already exact, however large the variance. CorrBound~\cite{corr} takes a different approach: it captures correlations through generalized inner products of degree vectors. We study which associations a single shared partition should preserve.

\paragraph{Our approach.} We introduce \pb{}, a pessimistic cardinality estimator for multiway equijoins with selection predicates. The idea is to use the join bound itself to decide which keys to separate. In the three-way example, each key $x$ has a degree profile $(d_R(x),d_S(x),d_T(x))$. Starting with one group, \pb{} considers splitting a group at a frequency threshold in any of the three columns. It scores each cut by the reduction in local bounds across column pairs, also accounting for the maximum frequency of the remaining column. The best cut determines a new group assignment for all three relations. We repeat this process up to the group budget, using only unfiltered frequencies.

For each group, \pb{} stores the row count, the largest key frequency, and the sum of squared frequencies. It also records summaries by filter value. At query time these statistics let us bound the contribution of each group after selection. When a relation joins on two different keys, counts for pairs of groups tell us which groups on one side can contribute matches on the other. We use these counts to propagate bounds through the query without revisiting the base relations.

The benefit of a good partition extends beyond isolating frequent keys. Holding every singleton key and every group size fixed, we reassigned the remaining keys in identifier order. On JOB-Join, this change alone raised the geometric mean estimate-to-truth ratio from 1.352 to 7.006 under the same inference rules.

\noindent\textbf{Our contributions are as follows.}
\begin{list}
    {\textbullet}{\setlength{\leftmargin}{1.25em}\setlength{\labelwidth}{.65em}\setlength{\labelsep}{.6em}\setlength{\itemsep}{.45em}\setlength{\parsep}{0pt}\setlength{\topsep}{.4em}}
    \item \textbf{Shared partitions.} We identify two sources of slack in grouped join bounds and derive the minimum number of groups needed to eliminate both. Keys that can share a group without loss for every two-way join may still need to be separated for a multiway join (Section~\ref{sec:score}).
    \item \textbf{Bound optimization.} With a variable number of columns, optimizing the shared partition is NP-hard even for two groups. We develop a greedy algorithm, prove that some frequency threshold reduces the partitioning loss whenever it is positive, and derive a lower bound on the optimal score for a given budget (Section~\ref{sec:theory}).
    \item \textbf{Partitioned inference.} We derive upper bounds for filtered equijoins on incidence trees and show how to reuse intermediate group summaries across the subplans of a query (Section~\ref{sec:method}).
    \item \textbf{Experimental evaluation.} We isolate the effect of key assignment, compare \pb{} with existing estimators, and construct databases with identical synopses to lower-bound the error that inference alone cannot remove (Section~\ref{sec:eval}).
\end{list}

%% file: sections/02-background.tex
\section{Background}\label{sec:background}
\paragraph{Queries.} We consider inner equijoins with conjunctions of equality, range, and membership predicates. We write $Q=R_1(\mathbf X_1)\Join\cdots\Join R_r(\mathbf X_r)$, where $R_i$ denotes a relation alias and $\mathbf X_i$ lists its join variables. Columns equated by the query share a variable. Each alias contributes at most one column to each join variable. In $R(X)\Join B(X,Y)\Join T(Y)$, the bridge relation $B$ joins with $R$ on $X$ and with $T$ on $Y$. Even if $X$ and $Y$ share a domain, they need not take the same value.

We estimate the number $N$ of tuples before aggregation under bag semantics. Let $R_i(\mathbf x_i)$ count rows of $R_i$ that satisfy its local predicates and have join values $\mathbf x_i$. A null on a join variable precludes a match; nulls on unused keys do not. For each assignment of the variables, every choice of one matching row per alias contributes one tuple. Thus the example above has cardinality
\begin{equation}\label{eq:chain}
 N=\sum_{x,y} R(x)\,B(x,y)\,T(y).
\end{equation}

\paragraph{Degree vectors and profiles.} Consider $m$ join columns that share a domain. Let $D$ be the set of non-null keys observed in at least one of these columns. For $x\in D$, let $d_i(x)$ count the occurrences of $x$ in column $i$, with zero for an absent key. These counts form a matrix with one row per key and one column per join column. Its $i$th column is the \emph{degree vector} $d_i=(d_i(x))_{x\in D}$. Its row for $x$ is the \emph{degree profile} $\mathbf d(x)=(d_1(x),\ldots,d_m(x))$.

For example, reading Figure~\ref{fig:alignment} in key order $(a,b,c,d)$ gives $d_R=(100,1,1,1)$ and $d_S=(1,100,1,1)$. Reading across relations at key $a$ gives $\mathbf d(a)=(100,1)$, whereas $\mathbf d(b)=(1,100)$. Sorting each degree vector in nonincreasing order gives its \emph{degree sequence} $d_i^\downarrow$~\cite{dsb,corr}. Both sequences are $(100,1,1,1)$, so they no longer distinguish these two profiles.

Let $f_i(x)\le d_i(x)$ count occurrences of $x$ after applying the local predicates on alias $i$. For $r$ aliases joining on $X$ alone, each key $x$ contributes $\prod_{i=1}^r f_i(x)$ tuples, so $N=\sum_{x\in D}\prod_{i=1}^r f_i(x)$.

For $1\le p<\infty$, the $\ell_p$ norm of a degree vector is $\norm{d}{p}=(\sum_{x\in D}d(x)^p)^{1/p}$~\cite{norm,lp}. In particular, $\norm{d}{1}$ counts non-null occurrences and $\norm{d}{2}^2$ is the self-join size. The maximum degree is $\norm{d}{\infty}=\max_{x\in D}d(x)$, taken to be zero for an empty domain.

\paragraph{Cardinality bounds.} Given a synopsis of a fixed database snapshot, a pessimistic estimator returns an integer $U\ge N$ without reading base rows at query time. Consider an unfiltered join $R(X)\Join S(X)$, whose size is $N=\langle d_R,d_S\rangle$. Each occurrence in $R$ matches at most $\norm{d_S}{\infty}$ occurrences in $S$. Applying the same argument in reverse gives the maximum-degree bound~\cite{shannon,pess}:
\[
 N\le \min\{\norm{d_R}{1}\norm{d_S}{\infty},\norm{d_R}{\infty}\norm{d_S}{1}\}.
\]
Given both degree sequences, the largest possible inner product pairs the largest entries, then the second largest, and so on. This gives the degree sequence bound $N\le\langle d_R^\downarrow,d_S^\downarrow\rangle$~\cite{dsb,safe}. With only the two $\ell_2$ norms, Cauchy--Schwarz gives $N\le\norm{d_R}{2}\norm{d_S}{2}$~\cite{norm,lp}. All three bounds are invariant under independent permutations of the keys in each column. The join size need not be.

%% file: sections/03-partition-loss.tex
\section{Shared Partitioning}\label{sec:score}
For a fixed budget of $K$ groups, \pb{} ranks partitions by how much they tighten join bounds. In Figure~\ref{fig:alignment}, exchanging two keys reduces the slack from $9{,}801$ to about $81$ tuples. With many columns, the same exchange can tighten one pair's bound and loosen another's. We normalize each pair's contribution so that a large join need not dominate the choice, then account for the cost of using group maxima in multiway joins.

\subsection{Two-Way Join Bounds}\label{sec:partition-bounds}
Let $\mathcal P$ partition the domain $D$ into at most $K$ nonempty groups. All $m$ columns use the same assignment of keys to groups. For columns $i,j$, let $N_{ij}=\sum_{x\in D}d_i(x)d_j(x)$ be the unfiltered join size and $d_i|_G$ the restriction of $d_i$ to group $G$. Applying Cauchy--Schwarz within each group gives
\begin{equation}\label{eq:grouped-pair}
    N_{ij}\le U_{ij}(\mathcal P)=\sum_{G\in\mathcal P}\norm{d_i|_G}{2}\,\norm{d_j|_G}{2}.
\end{equation}
To compare pairs of different sizes, we divide each bound and join size by the one-group bound $\norm{d_i}{2}\norm{d_j}{2}$. For each nonzero column $i$, write $a_i(x)=d_i(x)/\norm{d_i}{2}$ and $u_i(G)=\norm{d_i|_G}{2}/\norm{d_i}{2}$. Then
\begin{align*}
    \overline U_{ij}(\mathcal P)
     &=\frac{U_{ij}(\mathcal P)}{\norm{d_i}{2}\norm{d_j}{2}}
      =\sum_{G\in\mathcal P}u_i(G)u_j(G),\\
    \overline N_{ij}
     &=\frac{N_{ij}}{\norm{d_i}{2}\norm{d_j}{2}}
      =\sum_{x\in D}a_i(x)a_j(x).
\end{align*}
We set normalized quantities involving a zero column to zero. Summing over unordered pairs gives
\[
    C_2(\mathcal P)=\sum_{i<j}\overline U_{ij}(\mathcal P),\qquad
    J_2=\sum_{i<j}\overline N_{ij}.
\]
Since $J_2$ is independent of the partition, minimizing $C_2$ minimizes the total normalized two-way slack $C_2-J_2$. This objective cannot distinguish partitions that are exact for every pair. Such partitions can nevertheless give different bounds for a three-way join.

\subsection{A Shared Objective for Multiway Joins}\label{sec:objective}
Consider two keys with degree profiles $(1,1,1)$ and $(10,10,10)$. All three degree vectors are identical, so every pairwise bound is exact even with one group. For three columns $i,j,k$, a valid bound uses the maximum frequency of $k$ and applies Cauchy--Schwarz to $i,j$~\cite{norm}:
\[
    \sum_{x\in G}d_i(x)d_j(x)d_k(x)
    \le \norm{d_i|_G}{2}\,\norm{d_j|_G}{2}\,\norm{d_k|_G}{\infty}.
\]
With both keys in one group, the bound is $\sqrt{101}\cdot\sqrt{101}\cdot10=1{,}010$, but the join size is $1^3+10^3=1{,}001$. The maximum replaces the first key's frequency of 1 by 10. Separating the keys removes all nine excess tuples without changing $C_2$.

To capture this gain, let $h_k(x)=d_k(x)/\norm{d_k}{\infty}$ and $v_k(G)=\max_{x\in G}h_k(x)$, both zero for a zero column. The normalized three-way bound for $G$ is $u_i(G)u_j(G)v_k(G)$. For each pair we average over the $m-2$ possible choices of the third column, including zero columns:
\[
    C_3(\mathcal P)=\sum_{G\in\mathcal P}\sum_{i<j}u_i(G)u_j(G)
    \frac{\sum_{k\notin\{i,j\}}v_k(G)}{m-2}.
\]
For $m=2$, set $C_3=0$. A domain with only one declared column is augmented with an all-ones column for partitioning. Given a weight $\lambda\ge0$, the \emph{shared partitioning problem} is
\begin{equation}\label{eq:partition-problem}
    C_K^*=\min_{\mathcal P:\,|\mathcal P|\le K} C(\mathcal P),\qquad
    C(\mathcal P)=C_2(\mathcal P)+\lambda C_3(\mathcal P).
\end{equation}
This score ranks partitions using unfiltered columns. Query estimates use the tightest applicable bounds after selection, so a lower score need not improve every estimate.

\subsection{Partitioning Loss}\label{sec:slack}
Assigning each key to its own group makes every term exact. Let $J$ be the score of this singleton partition. The \emph{partitioning loss} is $C(\mathcal P)-J$. Since $J$ is fixed, a split that lowers $C$ by $\Delta$ removes exactly $\Delta$ units of loss. We decompose this loss into two nonnegative terms whose equality conditions determine which keys can share a group without loss.

\paragraph{Alignment loss.} For a nonzero column $i$, the squared normalized frequencies $p_i(x)=a_i(x)^2$ define a probability distribution on $D$. Grouping replaces it by $p_i^{\mathcal P}(G)=\sum_{x\in G}p_i(x)=u_i(G)^2$. For a group of positive mass, let $p_i^G(x)=p_i(x)/p_i^{\mathcal P}(G)$ for $x\in G$. We measure the difference between two key distributions by their squared Hellinger distance~\cite{pensia},
\[
    H^2(p_i,p_j)=1-\sum_{x\in D}\sqrt{p_i(x)p_j(x)}.
\]
The same definition applies to distributions over groups.

\noindent\textbf{Proposition 1 (alignment loss).} The normalized two-way slack equals the squared Hellinger distance lost by grouping, summed over column pairs:
\begin{align}
    C_2(\mathcal P)-J_2
    &=\sum_{i<j}\big[H^2(p_i,p_j)-H^2(p_i^{\mathcal P},p_j^{\mathcal P})\big]\nonumber\\
    &=\sum_{G\in\mathcal P}\sum_{i<j}u_i(G)u_j(G)H^2(p_i^G,p_j^G).\label{eq:loss}
\end{align}
We omit zero columns and terms with zero prefactors.
\begin{proof}
For each pair, $H^2(p_i,p_j)=1-\overline N_{ij}$ before grouping and $H^2(p_i^{\mathcal P},p_j^{\mathcal P})=1-\overline U_{ij}(\mathcal P)$ afterwards. Subtracting and summing gives the first equality. For the second, substitute $a_i(x)=u_i(G)\sqrt{p_i^G(x)}$ and likewise for $j$ into the pair's slack on $G$:
\begin{align*}
    &u_i(G)u_j(G)-\sum_{x\in G}a_i(x)a_j(x)\\
    &\quad=u_i(G)u_j(G)H^2(p_i^G,p_j^G).\qedhere
\end{align*}
\end{proof}
Thus two nonzero restricted vectors incur no alignment loss exactly when they are proportional. In Figure~\ref{fig:alignment}, all $9{,}801$ excess tuples in the left partition come from $\{a,b\}$; the vectors on $\{c,d\}$ are identical.

\paragraph{Alignment and peak losses.} Collecting the terms for pair $i,j$ in $G$ gives the weight $W_{ij}(G)=1+\frac{\lambda}{m-2}\sum_{k\notin\{i,j\}}v_k(G)$ for $m\ge3$, and $W_{ij}(G)=1$ otherwise. Hence
\[
    C(G)=\sum_{i<j}W_{ij}(G)u_i(G)u_j(G),\qquad
    C(\mathcal P)=\sum_{G\in\mathcal P}C(G).
\]
Let $w_{ij}(x)=W_{ij}(\{x\})$. Subtracting each key's singleton contribution separates two terms:
\begin{align*}
    A_{ij}(G)&=W_{ij}(G)\Big[u_i(G)u_j(G)-\sum_{x\in G}a_i(x)a_j(x)\Big],\\
    P_{ij}(G)&=\sum_{x\in G}a_i(x)a_j(x)\big[W_{ij}(G)-w_{ij}(x)\big].
\end{align*}
Here $A_{ij}$ is the weighted alignment loss, and $P_{ij}$ is the peak loss from replacing each third-column frequency by a group maximum. Both are nonnegative, and $C(\mathcal P)-J=\sum_G\sum_{i<j}(A_{ij}(G)+P_{ij}(G))$. A partition attains $J$ exactly when both terms vanish for every group and pair.

\paragraph{Lossless partitioning.} Two profiles lie on the same \emph{ray} if one is a positive multiple of the other. For each observed ray $\rho$, let $s_\rho$ count its positive coordinates and $\ell_\rho$ its distinct profiles.

\noindent\textbf{Theorem 1 (lossless group budget).} For $C_2$, the minimum number of groups attaining $J_2$ is the number of rays. For $C$ with $\lambda>0$, the minimum number attaining $J$ is
\[
    K_0=\sum_{\rho}\begin{cases}1,&s_\rho\le2,\\\ell_\rho,&s_\rho\ge3.\end{cases}
\]
\begin{proof}
By Eq.~\eqref{eq:loss}, zero alignment loss requires all nonzero columns restricted to a group to be proportional. Equivalently, the group's degree matrix has rank one: all its rows lie on one ray. This also suffices for $C_2$.

For $\lambda>0$, a ray with at most two positive coordinates incurs no peak loss because no third column contributes to a positive pair. Otherwise write $\mathbf d(x)=t_x\mathbf v$ for a representative profile $\mathbf v$ and $t_x>0$. Choose three positive coordinates $i,j,k$. The peak loss at $x$ from using $k$ with pair $i,j$ is a positive constant times $t_x^2(\max_{y\in G}t_y-t_x)$. It vanishes for every key only if all $t_x$ coincide. Hence each distinct profile on this ray needs its own group. Grouping by these classes attains the stated budget.
\end{proof}

%% file: sections/04-optimization.tex
\section{Optimizing Shared Partitions}\label{sec:theory}
When the budget is below the lossless group count of Theorem~1, every partition incurs some loss. Finding the partition with the least loss is NP-hard even for two groups. We therefore restrict the search to frequency thresholds and analyze how this restriction affects the quality of the resulting partition.

\subsection{Hardness of Optimal Partitioning}\label{sec:hard}
The difficulty comes from choosing a common assignment for many columns. It persists even when each column contains just one or two keys, each occurring once. Existing hardness results for entropy objectives~\cite{laber,impurity,bhatt} do not establish this for our join bounds.

\noindent\textbf{Theorem 2 (two groups).} Fix a nonnegative rational $\lambda$. Given a binary degree matrix with one or two ones per column and a rational threshold $T$, deciding whether a partition $\mathcal P$ exists with $|\mathcal P|\le2$ and $C(\mathcal P)\le T$ is NP-complete. The number of columns is part of the input; distinct columns may have identical degrees.
\begin{proof}[Proof sketch]
We reduce from Max-Cut~\cite{maxcut} on $r$ vertices with target $q$. Represent each vertex by a key. Adding $r$ isolated vertices and taking the complement converts the problem to finding a bisection cutting at most $r^2-q$ edges. In the resulting graph with $n=2r$ vertices and $h$ edges, let $D_0=100n(h+1)$. For each edge, create two columns containing its endpoints. For each vertex $v$, add $D_0-\deg(v)$ columns containing only $v$.

For a side of size $s$ with $c$ crossing edges, put $p=sD_0$. Its $p+c$ active columns have unit peak; only the $2c$ crossing columns have normalized norm $1/\sqrt2$ instead of one. Its cost is therefore
\[
 \tfrac12\big[(p+(\sqrt2-1)c)^2-p\big]\big[1+\tfrac{\lambda}{m-2}(p+c-2)\big].
\]
The private columns make every unbalanced partition more expensive than any bisection. Among bisections, each additional crossing edge increases the score by more than one, so rounding the target cost up to an integer preserves the decision. Scores lie in $\mathbb Q(\sqrt2)$ and can be compared exactly in polynomial time. The supplement gives the separation inequalities and bit bounds.
\end{proof}
\subsection{Greedy Partitioning}\label{sec:greedy}
Rather than consider all bipartitions of a group $G$, \pb{} tries a threshold $\tau$ on one column $\ell$ at a time. This gives $G_L=\{x\in G:d_\ell(x)\le\tau\}$ and $G_R=G\setminus G_L$. Since the singleton score $J$ is fixed, the reduction in partitioning loss is
\[
    \Delta=C(G)-C(G_L)-C(G_R).
\]
BestSplit finds the best cut within one group. GreedyPartition starts with one group and repeatedly applies the cut with the largest gain.

Keys with identical degree profiles always fall on the same side of a threshold. We therefore store each distinct profile once, weighted by the number of keys it represents. For example, keys $c$ and $d$ in Figure~\ref{fig:alignment} give the profile $(1,1)$ with weight two. They contribute $2\cdot1^2$ to each column's sum of squares but only $1$ to its maximum.

\paragraph{Scoring candidate cuts.} For each column $\ell$, we sort the profiles in $G$ by frequency in that column. Only boundaries between distinct frequencies yield different cuts. A prefix sum of weighted squares for each column gives the left child's squared norm; subtracting it from the group total gives the right child's. Prefix and suffix maxima give the two peaks. These statistics determine both child costs and hence the reduction $\Delta$ in partitioning loss.

For a child $A$, let $s_A=\sum_i u_i(A)$ and write $C_2(A),C_3(A)$ for its two score components. Rather than enumerate pairs and triples, we use
\begin{align*}
 2C_2(A)&=s_A^2-\sum_i u_i(A)^2,\\
 (m-2)C_3(A)&=\sum_k v_k(A)\big[C_2(A)-u_k(A)(s_A-u_k(A))\big].
\end{align*}
The second identity ($m\ge3$) excludes pairs containing $k$ before applying its peak. Each cut therefore costs $O(m)$ after preprocessing.

Algorithm~\ref{alg:best-split} scores each cut from these summaries without copying profiles. Only the winning cut is materialized.

\setcounter{topnumber}{1}
\begin{algorithm}[t]
\caption{\textsc{BestSplit}: select a threshold for one group}\label{alg:best-split}
\small
\algrenewcommand\algorithmicindent{1em}
\begin{algorithmic}[1]
\Require Weighted profiles $G$ with $|G|\ge 2$, peak weight $\lambda$
\Ensure Gain, group and best split $(\Delta^*,G,\ell^*,\tau^*)$
\State $\Delta^*\gets-\infty$
\For{$\ell=1,\ldots,m$}
    \State $S\gets\Call{Sort}{G,\ell}$
    \State Compute prefix sums of multiplicity-weighted squares
    \State Compute prefix and suffix maxima for each column
    \For{each distinct $\tau$ below the maximum in column $\ell$}
        \State $G_L,G_R\gets$ prefix with $d_\ell\le\tau$ and remaining suffix
        \State $\Delta\gets C(G)-C(G_L)-C(G_R)$
        \If{$\Delta>\Delta^*$}
            \State $(\Delta^*,\ell^*,\tau^*)\gets(\Delta,\ell,\tau)$
        \EndIf
    \EndFor
\EndFor
\State \Return $(\Delta^*,G,\ell^*,\tau^*)$
\end{algorithmic}
\end{algorithm}

\paragraph{Choosing the next group.} Algorithm~\ref{alg:partition} stores the best cut of each splittable group in a max-heap $Q$, including zero-gain cuts. Since splitting a group leaves all other gains unchanged, only the two children need scoring. Ties favor the earliest group, then the first column and lowest threshold.

\begin{algorithm}[t]
\caption{\textsc{GreedyPartition}: construct the shared partition}\label{alg:partition}
\small
\algrenewcommand\algorithmicindent{1em}
\begin{algorithmic}[1]
\Require Degree profiles $\mathbf d(x)$ for $x\in D$, budget $K$, weight $\lambda$
\Ensure A shared partition $\mathcal P$ of $D$ with $|\mathcal P|\le K$
\State \textbf{if} $D=\emptyset$ \textbf{then return} $\emptyset$
\State Merge identical profiles into a weighted set $A$; map keys via $\pi:D\to A$
\State $\mathcal P\gets\{A\}$; $Q\gets$ empty max-heap ordered by gain
\State \textbf{if} $|A|>1$ \textbf{then} $Q.\textsc{Push}(\textsc{BestSplit}(A,\lambda))$
\While{$|\mathcal P|<K$ and $Q\ne\emptyset$}
    \State $(\Delta,G,\ell,\tau)\gets Q.\textsc{PopMax}()$
    \State $G_L\gets\{\mathbf v\in G:v_\ell\le\tau\}$; $G_R\gets G\setminus G_L$
    \State $\mathcal P\gets(\mathcal P\setminus\{G\})\cup\{G_L,G_R\}$
    \For{$H\in\{G_L,G_R\}$}
        \State \textbf{if} $|H|>1$ \textbf{then} $Q.\textsc{Push}(\textsc{BestSplit}(H,\lambda))$
    \EndFor
\EndWhile
\State \Return $\{\pi^{-1}(G):G\in\mathcal P\}$ \Comment{Map profiles back to keys}
\end{algorithmic}
\end{algorithm}

With $P$ distinct profiles and tree height $h$, we scan each profile at most $h+1$ times per column. Sorting and scoring take $O((h+1)P(m\log(2P)+m^2))$ work after compression. For $b\le\min(P,K)$ final groups the heap adds $O(b\log(2b))$ work, and $h$ can reach $b-1$. Scratch space is $O(mP+b)$ words, excluding the $O(|D|)$ map~$\pi$.

\subsection{Analysis of Threshold Splits}
Greedy splitting strictly reduces partitioning loss as long as the loss is positive and the budget allows another group. Yet even the best threshold split can be arbitrarily far from optimal.

\noindent\textbf{Proposition 2 (strict progress).} In exact arithmetic, $G$ admits a threshold with $\Delta>0$ if and only if $C(G)>\sum_{x\in G}C(\{x\})$.
\begin{proof}[Proof sketch]
Suppose no cut improves $G$. Then for every threshold, all columns with positive mass in $G$ send the same fraction of their squared mass to the left child. This forces the columns to be proportional within $G$. Any remaining peak loss would then be reduced by separating smaller profiles from larger ones on the same ray. Conversely, the singleton score lower-bounds every refinement. The supplement gives the full proof.
\end{proof}

\noindent\textbf{Proposition 3 (unbounded approximation ratio).} Even for two columns and $K=2$, the ratio of the best threshold score to $C_K^*$ is unbounded.
\begin{proof}
For integer $t\ge2$, take the profiles
\[
 (t,1),\quad (1,t),\quad(t^2,t),\quad(t,t^2)
\]
with multiplicities $t^2,t^2,1,1$, respectively. Grouping the first profile with the third and the second with the fourth makes each pair proportional and attains the exact join size $4t^3$. Every threshold cut isolates one profile. In the other group, each column retains squared mass at least $t^4$, so its bound is at least $t^4$. The common normalizer cancels, leaving a ratio of at least $t/4$.
\end{proof}

\setcounter{topnumber}{2}
\subsection{Bounding the Optimality Gap}\label{sec:mixed}
Proposition~3 concerns the worst case over all inputs. For a given greedy partition $\widehat{\mathcal P}$, the singleton score $J$ already gives a lower bound on the optimum. When $K$ is below the lossless budget of Theorem~1, however, no feasible partition attains $J$. A lower bound that accounts for the budget can give a tighter certificate. For any lower bound $L$ on $C_K^*$,
\[
 0\le C(\widehat{\mathcal P})-C_K^*\le C(\widehat{\mathcal P})-L.
\]
We relax the requirement that all column pairs share the same partition. Let $\mathcal P_{ij}$ range over partitions of $D$ into at most $K$ groups. For the two-way objective, the sum of the independent minima is $L_K=\sum_{i<j}\min_{\mathcal P_{ij}}\overline U_{ij}(\mathcal P_{ij})$.

To retain peak information, we scale both normalized frequencies at key $x$ by $\sqrt{w_{ij}(x)}$, using the singleton weight from Section~\ref{sec:slack}. This gives the weighted group cost and its independent minimum summed over pairs:
\begin{align*}
 b_{ij}(G)&=\prod_{r\in\{i,j\}}\left(\sum_{x\in G}w_{ij}(x)a_r(x)^2\right)^{1/2},\\
 L_K^{\rm mix}&=\sum_{i<j}\min_{\mathcal P_{ij}}\sum_{G\in\mathcal P_{ij}}b_{ij}(G).
\end{align*}
Scaling both coordinates equally preserves their ratio. Thus the same dynamic program over keys ordered by frequency ratio computes both minima~\cite{burshtein92,kurkoski14,sakai,he}.

\noindent\textbf{Theorem 3 (weighted lower bound).} For any partition $\widehat{\mathcal P}$ of $D$ into at most $K$ groups, the following inequalities hold:
\[
 J+(L_K-J_2)\le L_K^{\rm mix}\le C_K^*\le C(\widehat{\mathcal P}).
\]
\begin{proof}
Replacing each singleton weight by the group weight can only increase the cost, since $w_{ij}(x)\le W_{ij}(G)$ for $x\in G$. Hence $b_{ij}(G)\le W_{ij}(G)u_i(G)u_j(G)$. Summing over a shared optimum and then allowing each pair to choose its own partition gives $L_K^{\rm mix}\le C_K^*$. The last inequality follows from feasibility.

For the first inequality, fix a pair and a group. Write $e(x)=w_{ij}(x)-1\ge0$. Apply Cauchy--Schwarz to the two vectors
\[
 \Big(u_r(G),\big(\sqrt{e(x)}\,a_r(x)\big)_{x\in G}\Big),\quad r\in\{i,j\}.
\]
The product of their norms is $b_{ij}(G)$, so their inner product gives
\[
 b_{ij}(G)\ge u_i(G)u_j(G)+\sum_{x\in G}e(x)a_i(x)a_j(x).
\]
Summing over groups, the second term covers every key exactly once, regardless of the partition. We can therefore minimize the first term independently for each pair. Summing over pairs gives $L_K^{\rm mix}\ge L_K+(J-J_2)$, as claimed.
\end{proof}

For example, on the STATS user domain at $K=4$, the greedy score is at most $1.50$ times the optimum. This is an objective-score bound (Section~\ref{sec:objective}). At $K=256$, the weighted bound closes less than $0.01\%$ of the gap between $J$ and the greedy score on either STATS domain, leaving most of the remaining loss unexplained.

%% file: sections/05-inference.tex
\section{Partitioned Inference}\label{sec:method}
\pb{} summarizes an intermediate join in the same form as a base column. Combining branch summaries at one root bounds the entire join.

\begin{figure}[t]
\centering\small
\captionsetup[subfigure]{font=small,labelfont=normalfont,skip=2pt,justification=centering}
\begin{subfigure}[b]{.49\linewidth}\centering\includegraphics[width=.97\linewidth]{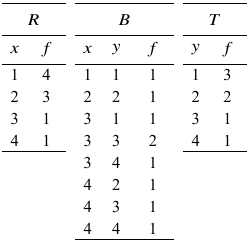}
\caption{Key frequencies}\label{fig:messages-keys}
\end{subfigure}\hfill
\begin{subfigure}[b]{.49\linewidth}\centering\includegraphics[width=.97\linewidth]{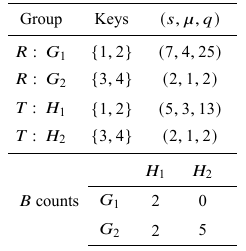}
\caption{Group statistics}\label{fig:messages-groups}
\end{subfigure}\par\medskip
\begin{subfigure}[b]{.49\linewidth}\centering\includegraphics[width=.97\linewidth]{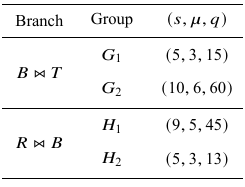}
\caption{Branch summaries}\label{fig:messages-branches}
\end{subfigure}\hfill
\begin{subfigure}[b]{.49\linewidth}\centering\includegraphics[width=.97\linewidth]{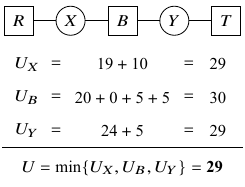}
\caption{Root bounds}\label{fig:messages-bounds}
\end{subfigure}
\caption{Estimating $R(X)\Join B(X,Y)\Join T(Y)$. The minimum root bound is 29 for a join of size 28.}\label{fig:messages}
\Description{The two groups on X contribute 19 and 10, the four bridge cells contribute 20, 0, 5 and 5, and the two groups on Y contribute 24 and 5.}
\end{figure}

Figure~\ref{fig:messages} illustrates $R(X)\Join B(X,Y)\Join T(Y)$ from Eq.~\eqref{eq:chain}. The pair $(3,3)$ occurs twice in $B$ and contributes two of the 28 matches. Panel (b) shows a subset of the stored statistics.

\subsection{Partitioned Statistics}\label{sec:local}
\paragraph{Column summaries.} For each join column $i$ and group $G$ in its domain, we store the mass, peak and second frequency moment~\cite{ams,jointrack}:
\[
 s_G=\sum_{x\in G}d_i(x),\quad \mu_G=\max_{x\in G}d_i(x),\quad q_G=\sum_{x\in G}d_i(x)^2.
\]
For $R$ on $G_1=\{1,2\}$, the triple is $(4+3,\max\{4,3\},4^2+3^2)=(7,4,25)$.

\paragraph{Pair grids.} A column summary describes one group. A cell $c=(G,H)$ in the sparse grid for $B$ describes rows satisfying both $x\in G$ and $y\in H$. For example, the seven rows of $B$ in $G_2$ split into two in $(G_2,H_1)$ and five in $(G_2,H_2)$. For each occupied cell we store its row count $n_c$ and the maximum number of rows sharing one $x$ or one $y$, denoted $p_c^X$ and $p_c^Y$, respectively. We build a grid for each pair of join columns within a relation, retaining duplicates and excluding nulls only on the projected columns.

\paragraph{Selections.} For each observed non-null value of each filter attribute, we also store column triples and cell counts. For a range or set of values, we sum qualifying counts, masses and peaks. We cannot add second moments: a key occurring once under each of two values contributes $2^2$, not $1^2+1^2$. For one value we use its stored moment; for several we use $\min\{q_G,s\mu\}$ with the selected mass and peak bounds. We intersect bounds from different predicates and the unfiltered statistics by coordinatewise minima. We update $n_c$ with the resulting cell count bound and cap $p_c^X,p_c^Y$ at $n_c$.

\subsection{Computing a Join Bound}\label{sec:tree}
The \emph{incidence graph} connects each relation alias to its join variables. We consider trees. In Figure~\ref{fig:messages}, $R.X$ and $B.X$ share node $X$; $B.Y$ and $T.Y$ share node $Y$. Relation $B$ connects the two.

\paragraph{A bound at $X$.} Choose $X$ as the root. If we knew the frequencies of $B\Join T$ on $X$, we could treat that entire branch as one input to a two-way join with $R$:
\[
 F_{B\to X}(x)=\sum_y B(x,y)T(y),\qquad N=\sum_x R(x)F_{B\to X}(x).
\]
Rather than materialize this vector as in exact sum-product inference~\cite{abokhamis2016faq,kschischang2001factor}, we bound its three statistics in each group.

More generally, cutting an edge $(u,v)$ leaves a branch on the $u$ side. Let $F_{u\to v}(x)$ count matches in that branch with key $x$ on the cut edge. The \emph{branch summary} $\sigma_{u\to v}$ stores one triple per group. For $F=F_{u\to v}$ it satisfies
\begin{equation}\label{eq:message}
 s_G\ge\sum_{x\in G}F(x),\quad \mu_G\ge\max_{x\in G}F(x),\quad q_G\ge\sum_{x\in G}F(x)^2.
\end{equation}
\begin{figure}[!t]
\centering\includegraphics[width=.96\linewidth]{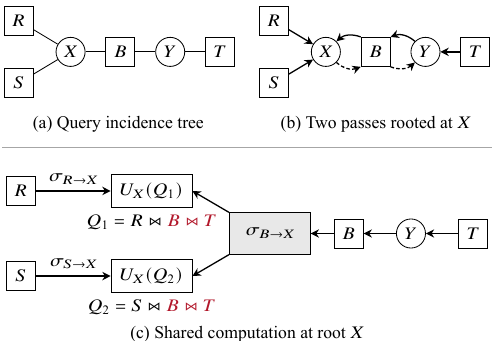}
\caption{Inference for $R(X)\Join S(X)\Join B(X,Y)\Join T(Y)$. In (b), solid and dashed arrows denote the first and second passes, respectively. In (c), red marks the common branch $B\Join T$. Both subplans reuse its shaded summary $\sigma_{B\to X}$.}\label{fig:reuse}
\Description{R and S join B on X. B joins T on Y. The two traversals compute bounds at X, B, and Y. Two subplans reuse the same summary of B joined with T.}
\end{figure}

Orient the edges toward the root. Each leaf relation sends its selected column summary. A variable combines branches on the same key; a relation transfers a summary between keys. We may always cap $\mu$ at $s$ and $q$ at $s\mu$.

\paragraph{Variable nodes.} At a fixed key, any match in one branch can be combined with any match in another, so their counts multiply. For two incoming triples on the same group, the product has bounds
\begin{align*}
 s&=\min\{s_1\mu_2,s_2\mu_1,\lfloor\sqrt{q_1q_2}\rfloor\},\\
 \mu&=\min\{s,\mu_1\mu_2\},\qquad
 q=\min\{s\mu,q_1\mu_2^2,q_2\mu_1^2\}.
\end{align*}
We bound mass by either peak or by Cauchy--Schwarz, and apply the peak argument to squared counts for $q$. A single input passes through unchanged. We combine multiple inputs successively in input order. At a variable root we need only the mass. For three or more branches we also try each pair:
\[
 \min_{i<j}\lfloor\sqrt{q_iq_j}\rfloor\prod_{k\notin\{i,j\}}\mu_k.
\]
These candidates bound the same matches. We take their minimum with the successively combined mass within each group, then sum over disjoint groups.

\paragraph{Relation nodes.} To reach $X$ from $T$, node $Y$ simply forwards $T$'s summary to $B$. Let $(s_H,\mu_H,q_H)$ be its triple for group $H$. For each cell $c=(G,H)$, the contribution to $F_{B\to X}(x)$ is $\sum_{y\in H}B(x,y)T(y)$ for $x\in G$. Its mass and peak are bounded by
\begin{align*}
 s_c&=\min\{n_c\mu_H,p_c^Y s_H\},\\
 \mu_c&=\min\{s_c,p_c^X\mu_H,\lfloor\sqrt{p_c^X p_c^Y q_H}\rfloor\}.
\end{align*}
Each row matches at most $\mu_H$ times, and each $y$ occurs in at most $p_c^Y$ rows. For fixed $x$, the vector $(B(x,y))_{y\in H}$ has mass at most $p_c^X$ and peak at most $p_c^Y$. Its squared norm is therefore at most $p_c^Xp_c^Y$, giving the last peak bound by Cauchy--Schwarz.

\paragraph{From cells to a group.} Different keys may attain the peaks of different cells in the same row. Let $(s_G^B,\mu_G^B,q_G^B)$ summarize $B.X$ after selection. For one fixed $x\in G$, its row counts $t_c$ across cells sum to at most $\mu_G^B$. Thus the following shared degree budget also bounds the output peak:
\begin{equation}\label{eq:rowcap}
 D_G=\max_{0\le t_c\le p_c^X,\ \sum_c t_c\le\mu_G^B}\sum_{c=(G,H)}\mu_H t_c.
\end{equation}
Fill cells in decreasing order of $\mu_H$; this greedy order maximizes $D_G$ because each unit of $t_c$ consumes one unit of the shared budget and gains $\mu_H$. Let $w_G$ be the largest incoming peak $\mu_H$ among the occupied cells in row $G$, or zero for an empty row. Each occurrence contributes at most $w_G$ matches. Thus the mass scales by at most $w_G$ and the second moment by at most $w_G^2$. Combining these bounds gives the outgoing triple in $\sigma_{B\to X}$:
\begin{align*}
 s'_G&=\min\{\textstyle\sum_H s_{(G,H)}, w_G s_G^B\},\\
 \mu'_G&=\min\{s'_G,\textstyle\sum_H\mu_{(G,H)},D_G\},\\
 q'_G&=\min\{s'_G\mu'_G,w_G^2q_G^B\}.
\end{align*}

\begin{algorithm}[!t]
\caption{Computing root bounds by rerooting}\label{alg:infer}
\small
\algrenewcommand\algorithmicindent{1em}
\begin{algorithmic}[1]
\Require Query $Q$ with incidence tree $\mathcal T$, synopsis $\mathcal S$
\Ensure Upper bound $U$ on the join size $N$
\State Apply local predicates to the summaries in $\mathcal S$
\State Root $\mathcal T$ at any join variable $r$
\Statex \textit{Bottom-up pass: children before parents}
\For{each nonroot node $u$ in decreasing depth}
    \State $v\gets\Call{Parent}{u}$
    \State $\sigma_{u\to v}\gets\Call{Summarize}{u,v}$ \Comment{Eq.~\eqref{eq:send}}
\EndFor
\State $U\gets\Call{RootBound}{r}$
\Statex \textit{Top-down pass: parents before children}
\For{each node $u$ in increasing depth}
    \For{each nonleaf child $v$ of $u$}
        \State $\sigma_{u\to v}\gets\Call{Summarize}{u,v}$ \Comment{Exclude $\sigma_{v\to u}$}
        \State $U\gets\min\{U,\Call{RootBound}{v}\}$
    \EndFor
\EndFor
\State \Return $U$
\end{algorithmic}
\end{algorithm}

\paragraph{Completing the example.} In Figure~\ref{fig:messages}(b), only $H_1$ contributes to $G_1$. Its cell has $(n_c,p_c^X,p_c^Y)=(2,1,1)$. With $T$'s triple $(5,3,13)$ we get $s_c=\min\{6,5\}=5$ and $\mu_c=3$. Since $B.X$ has two unit frequencies in $G_1$, $q'_{G_1}=\min\{5\cdot3,3^2\cdot2\}=15$. For $G_2$, both cells have mass bound 5 and peak bound 3. The marginal triple $(7,4,25)$ and incoming peaks 3 and 1 give $D_{G_2}=1\cdot3+3\cdot1=6$. Thus $s'_{G_2}=10$, $\mu'_{G_2}=6$ and $q'_{G_2}=\min\{10\cdot6,3^2\cdot25\}=60$. Combining the two triples in (c) with $R$ at $X$ gives
\begin{align*}
 G_1 &: \min\{7\cdot3,4\cdot5,\lfloor\sqrt{25\cdot15}\rfloor\}=19,\\
 G_2 &: \min\{2\cdot6,1\cdot10,\lfloor\sqrt{2\cdot60}\rfloor\}=10.
\end{align*}
Thus the bound at root $X$ is $U_X=29$.

\paragraph{Other roots.} For a variable or nonleaf relation node $r$, let $U_r$ denote the bound evaluated at $r$, using all branch summaries incident to $r$. Leaf relations, each with one incident variable, are not candidates; their summaries already enter that variable. The exact count is independent of the root, but the bound need not be. In Figure~\ref{fig:messages}(d), combining $R\Join B$ with $T$ at $Y$ gives $U_Y=24+5=29$.

At a relation root $B$, both branches enter the grid. With incoming triples indexed by $G$ and $H$, each cell contributes at most
\[
 \min\{n_c\mu_G\mu_H,\ p_c^Xs_G\mu_H,\ p_c^Y\mu_Gs_H\}.
\]
Cells in a row share a bound on matches before joining the opposite branch. We enforce this constraint on both axes (see supplement). In Figure~\ref{fig:messages}(d), the first cell gives $\min\{2\cdot4\cdot3,7\cdot3,4\cdot5\}=20$. Thus $U_B=20+0+5+5=30$ and $\min\{U_X,U_B,U_Y\}=29$.

\paragraph{Relations with three or more join columns.}\label{sec:pairwise}
Suppose the bridge in Figure~\ref{fig:messages} also joins on $Z$. Rather than build a three-dimensional grid for $B(X,Y,Z)$, \pb{} stores a grid for each pair of columns. To summarize the branch at $X$, we can use the grid on $(X,Y)$ as before and bound the number of matches on $Z$ by the largest peak $M_Z$ in the branch summary on $Z$. Each row of $B$ can then contribute at most $M_Z$ times as many matches as it did before adding the $Z$ branch. Thus a summary $(s,\mu,q)$ computed from the $(X,Y)$ grid gives the bounds $(M_Zs,M_Z\mu,M_Z^2q)$. The last factor is squared because $q$ bounds a sum of squared counts.

We repeat the calculation with the $(X,Z)$ grid and the peak on $Y$, then take the smaller bound for each component. With more columns, we multiply the peaks of all omitted branches. At a relation root, we take the minimum over all pairs of active columns. Pair grids can miss dependencies among three or more columns; the supplement gives a counterexample.

\noindent\textbf{Theorem 4 (upper bound guarantee).} On an incidence tree, any shared partitions yield $U_r\ge N$ under bag semantics for every variable or nonleaf relation root $r$. Hence $U=\min_r U_r\ge N$.
\begin{proof}
Fix a root and proceed from the leaves toward it. Leaf summaries satisfy Eq.~\eqref{eq:message}. Variable nodes bound pointwise products of branch counts, and relation nodes bound sums over eligible row occurrences. Thus each outgoing summary preserves Eq.~\eqref{eq:message}. At a variable root the groups partition the matches by key. At a relation root each projection retains every eligible occurrence and assigns it to one cell. Both root rules therefore bound the entire join.
\end{proof}

\subsection{Reusing Branch Summaries}\label{sec:sharing}
Computing each $U_r$ independently would summarize the same branches repeatedly. A directed summary depends only on the sending side of the cut, for a fixed output variable, input order and parenthesization. With $\Gamma(u)$ denoting the neighbors of $u$, the local rule $\Phi_{u\to v}$ excludes the incoming branch through $v$:
\begin{equation}\label{eq:send}
 \sigma_{u\to v}=\Phi_{u\to v}\big((\sigma_{w\to u})_{w\in\Gamma(u)\setminus\{v\}}\big).
\end{equation}
We write \textsc{Summarize}$(u,v)$ for the operation that applies this rule, and \textsc{RootBound}$(r)$ for the operation that uses all neighbors of $r$ to bound the entire join.

\paragraph{Reuse across roots.} Algorithm~\ref{alg:infer} uses standard tree rerooting. The first pass computes summaries toward an initial root $r$ and yields $U_r$. Every other candidate now lacks only the summary from its parent. The second pass supplies it before evaluating that candidate. Each required directed summary is computed once, with the same inputs as an independent evaluation rooted at $v$ would use in Eq.~\eqref{eq:send}. Thus reuse preserves the bounds of Theorem~4.

In Figure~\ref{fig:reuse}(a,b), the first pass combines $R$, $S$ and $B\Join T$ at $X$ to obtain $U_X$. To obtain $U_B$, we combine only $R$ and $S$ to form $\sigma_{X\to B}$ and reuse $\sigma_{Y\to B}$. Continuing to $Y$, we combine the new $\sigma_{B\to Y}$ with the saved $\sigma_{T\to Y}$ to obtain $U_Y$.

\paragraph{Reuse across subplans.} In Figure~\ref{fig:reuse}(c), $Q_1=R\Join B\Join T$ and $Q_2=S\Join B\Join T$ differ only to the left of $X$. With identical filters on $B$ and $T$, both use $\sigma_{B\to X}=\Phi_{B\to X}(\sigma_{Y\to B})$:
\begin{align*}
 U_X(Q_1)&=\textsc{RootBound}_X(\sigma_{R\to X},\sigma_{B\to X}),\\
 U_X(Q_2)&=\textsc{RootBound}_X(\sigma_{S\to X},\sigma_{B\to X}).
\end{align*}
The shaded node stores the two triples from Figure~\ref{fig:messages}(c). Caching only the cardinality of $B\Join T$ would lose the distinction between the two groups of $X$.

\pb{} builds a computation DAG for the subplans of one query. We merge identical operations with the same ordered inputs, table, active columns, predicates and output variable where applicable. Each node is evaluated once per batch.

%% file: sections/06-evaluation.tex
\section{Evaluation}\label{sec:eval}
We evaluate the accuracy, estimation time, and space requirements of \pb{}, their effect on PostgreSQL query plans, and the contribution of shared partitioning.

\begin{figure*}[t]
\centering\includegraphics[width=\textwidth]{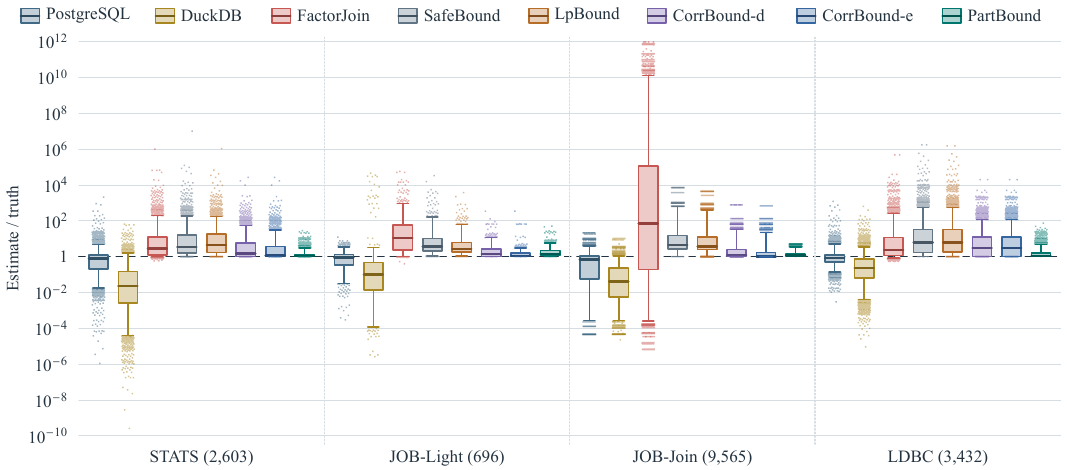}
\caption{Estimation errors across all join subplans. Whiskers mark the 5th and 95th percentiles; the dashed line marks exact estimates, and quantiles include estimates outside the plotted range.}\label{fig:accuracy}
\Description{Eight estimators on four workloads. The dashed line marks one. PartBound never falls below the line. The workloads are STATS, JOB-Light, JOB-Join and LDBC.}
\end{figure*}
\subsection{Experimental Setup}\label{sec:setup}
\begin{table}[t]
\caption{Workload characteristics. Schema counts include only tables and columns used by the workload.}\label{tab:workloads}
\centering\small\setlength{\tabcolsep}{1.5pt}
\begin{tabular*}{\linewidth}{@{\extracolsep{\fill}}lrrrr@{}}
\toprule
\textit{Schema} & STATS & JOB-Light & JOB-Join & LDBC\\
\midrule
Relations & 8 & 6 & 21 & 9\\
Rows (millions) & 1.03 & 62.12 & 74.19 & 11.93\\
Join columns & 13 & 6 & 35 & 18\\
Key domains & 2 & 1 & 11 & 5\\
Filter columns & 22 & 8 & 0 & 11\\
\midrule
\multicolumn{5}{@{}l}{\textit{Workload totals}}\\
Queries & 146 & 70 & 31 & 240\\
Join subplans & 2,603 & 696 & 9,565 & 3,432\\
\bottomrule
\end{tabular*}
\end{table}

\paragraph{Workloads.} Table~\ref{tab:workloads} covers four workloads on three datasets. STATS~\cite{cebench} is heavily filtered. On IMDb~\cite{job15}, JOB-Light~\cite{mscn} poses filtered star joins and JOB-Join~\cite{lp} large unfiltered snowflake joins. On LDBC SNB BI SF1~\cite{ldbcbi}, we construct filtered joins over multiple join variables.
We evaluate all connected join subplans involving at least two aliases, including the full join of each query. This yields 16,296 subplans across 487 queries.

\paragraph{Baselines.} We compare \pb{} against three classes of estimators. The traditional optimizers of PostgreSQL 18.6 and DuckDB 1.4.5 supply a separate \texttt{EXPLAIN} estimate for each subplan. Among the pessimistic estimators, SafeBound~\cite{safe} compresses degree sequences, LpBound~\cite{lp} uses their $\ell_p$-norms, and CorrBound~\cite{corr} correlates degree vectors across columns in two variants, tensor decomposition (CorrBound-d) and uncompressed degree vectors (CorrBound-e). FactorJoin~\cite{factor} models join queries as factor graphs and estimates cardinalities through probabilistic inference. We adapt CorrBound~\cite{cart} to JOB-Join and LDBC, and FactorJoin to LDBC.

\paragraph{Metrics.} We report the median and 95th percentile of the estimate-to-truth ratio $\widehat N/N$ across subplans and the geometric mean (GM) for upper bounds. All 16,296 subplans have positive cardinality. Unlike Q-error, this ratio distinguishes underestimates from overestimates. We count $\widehat N<(1-10^{-8})N$ as an underestimate.

\paragraph{Configuration.} We use $\lambda=3$ and $K=1{,}024$ on all four workloads. Each \pb{} synopsis fits in 32 MB. We measure runtime on a 16-core AMD Ryzen 9 7950X running Linux. For plan execution, PostgreSQL 18.6 uses four CPUs and 24 GiB of memory (4 GB shared buffers, 2 GB per sort or hash), with parallel queries, JIT, GEQO, and Memoize disabled.
\subsection{Estimation Errors}\label{sec:errors}
Among the pessimistic estimators in Figure~\ref{fig:accuracy}, \pb{} has the lowest 95th-percentile ratio on STATS, JOB-Join and LDBC. CorrBound-e leads on JOB-Light. Only \pb{} and LpBound avoid underestimation across all 16,296 subplans.

\begin{table*}[t]
\caption{Construction time (Build, s), total single-core estimation time for all join subplans (Est., s), and stored statistics (MB).}\label{tab:cost}
\centering\small\setlength{\tabcolsep}{2pt}
\begin{tabular*}{\linewidth}{@{\extracolsep{\fill}}lrrrrrrrrrrrr@{}}\toprule
&\multicolumn{3}{c}{STATS}&\multicolumn{3}{c}{JOB-Light}&\multicolumn{3}{c}{JOB-Join}&\multicolumn{3}{c}{LDBC}\\
\cmidrule(lr){2-4}\cmidrule(lr){5-7}\cmidrule(lr){8-10}\cmidrule(lr){11-13}
Method & Build & Est. & MB & Build & Est. & MB & Build & Est. & MB & Build & Est. & MB\\\midrule
FactorJoin & 39.99 & 11.56 & 6.30 & 417.57 & 11.27 & 37.69 & 397.13 & 5.92 & 0.05 & 96.09 & 14.22 & 4.42\\
SafeBound & 181.71 & 12.13 & 6.25 & 440.91 & 1.98 & 1.83 & 45.26 & 69.66 & 0.04 & 64.66 & 10.03 & 1.45\\
LpBound & 48.25 & 95.09 & 4.21 & 31.09 & 14.76 & 1.32 & 44.27 & 283.25 & 0.54 & 34.91 & 79.10 & 1.06\\
CorrBound-d & 77.91 & 151.67 & 119.39 & 274.28 & 27.19 & 140.34 & 174.41 & 207.70 & 25.76 & 94.36 & 45.18 & 301.44\\
CorrBound-e & 77.91 & 159.52 & 193.44 & 259.34 & 44.42 & 584.08 & 173.94 & 209.80 & 176.78 & 93.83 & 51.20 & 929.40\\
\pb{} & 2.35 & 3.03 & 15.61 & 38.38 & 0.32 & 25.72 & 98.06 & 239.95 & 23.28 & 14.14 & 35.96 & 31.33\\
\bottomrule\end{tabular*}
\end{table*}
For PostgreSQL and DuckDB, a low 95th percentile can mask severe underestimation. On STATS, they underestimate 1,626 and 2,405 of the 2,603 subplans, respectively. Their estimates fall below a tenth of the true count on 404 and 1,812 subplans. SafeBound underestimates three STATS subplans. On JOB-Light, each CorrBound variant underestimates 68 subplans, all by less than 1\%.

FactorJoin errs in both directions within a query. In 25 of 31 JOB-Join queries, one subplan ratio falls below 0.1 and another exceeds 10. At least one ratio exceeds 10 in 58 of 70 JOB-Light queries and 160 of 240 LDBC queries.

\paragraph{STATS} The median ratios are 1.09 for \pb{}, 1.13 for CorrBound-e, 1.50 for CorrBound-d, 3.46 for SafeBound, and 4.32 for LpBound. As Figure~\ref{fig:alignment} illustrates, degree sequences are invariant under key permutations, so their bounds must allow heavy keys to coincide even when they do not. \pb{} favors separating keys with nonproportional profiles because grouping them incurs alignment loss (Section~\ref{sec:slack}). CorrBound-e matches keys across columns, so its median is close; the difference lies in the tail: it exceeds ten times the true count on 307 subplans against 19 for \pb{}, with 95th percentiles of 29.73 and 3.08.

\paragraph{JOB-Light.} CorrBound-e is more accurate than \pb{} (median 1.07 versus 1.37, 95th percentile 2.94 versus 5.73). Both give substantially tighter bounds than LpBound and SafeBound, whose 95th percentiles reach 62.23 and 160.31, respectively. In these star joins, CorrBound-e matches frequencies key by key on the shared variable. \pb{} groups keys by their unfiltered frequencies, but selections can change which keys are most frequent within a group. Using group maxima for additional columns can then overstate the number of matches (Section~\ref{sec:slack}). Across the 70 full queries, any guaranteed upper bound based on this synopsis retains at least 49.7\% of \pb{}'s total log error.

\paragraph{JOB-Join.} \pb{}'s advantage lies in the upper tail, not the median. CorrBound-e's median ratio is near one, yet 1,240 of 9,565 ratios exceed 10. Pairwise statistics leave some cross-branch matches unresolved. \pb{} restricts matches to shared groups (Section~\ref{sec:join-size}); its largest observed ratio is 5.22.

\paragraph{LDBC} \pb{} has a median ratio of 1.08 versus 3.01 for CorrBound-e. Its estimates exceed ten times the true count on 52 of 3,432 subplans, compared with 1,003 for CorrBound-e. The gap widens on the 1,748 subplans with a filter and multiple join variables: the 95th percentiles are 6.60 and 270.12, respectively. \pb{} intersects per-value bounds (Section~\ref{sec:local}), whereas LpBound and CorrBound map predicates to the first covering histogram interval, which is unbounded for 938 subplans. Even on the 1,066 subplans whose predicates match histogram endpoints or most common values exactly, GM is 1.72 for \pb{}, 4.87 for CorrBound-e and 17.35 for LpBound.

\begin{figure}[!t]
\centering\includegraphics[width=.97\linewidth]{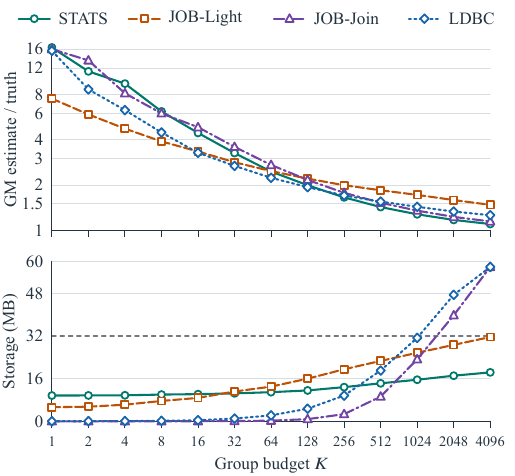}
\caption{Error and storage as $K$ increases. The dashed line marks 32 MB. The $K$ and error axes are logarithmic.}\label{fig:width}
\Description{Each workload has 13 measurements. Storage exceeds 32 MB for JOB-Join and LDBC starting at 2,048 groups. As the group budget doubles from 1 to 4,096, GM falls from 16.43 to 1.10 on STATS, 7.51 to 1.48 on JOB-Light, 16.01 to 1.15 on JOB-Join, and 15.61 to 1.26 on LDBC.}
\end{figure}
\subsection{Estimation Time}\label{sec:time}
\pb{} is the fastest estimator in Table~\ref{tab:cost} on STATS and JOB-Light. It estimates all 2,603 STATS subplans in 3.03 s versus 11.56 s for the next-fastest method, and all 696 JOB-Light subplans in 0.32 s versus 1.98 s. We report medians of three single-core workload totals, including parsing, preparation, and inference.

\pb{} shares branch summaries across subplans through the computation DAG of Section~\ref{sec:sharing}. It evaluates each distinct operation once per parent query. The amortized cost per subplan is 1.2 ms on STATS and 0.5 ms on JOB-Light.

The cost rises to 25 ms per subplan on JOB-Join, where subplans contain up to fourteen aliases and a single query can require 2,018 estimates. Even with reuse, \pb{} takes 239.95 s, more than CorrBound-e (209.80 s) but less than LpBound (283.25 s). On LDBC, \pb{} takes 35.96 s, or 10.5 ms per subplan.
\subsection{Space Requirements and Construction Time}\label{sec:space}
\pb{} synopses occupy 15.61 to 31.33 MB, more than LpBound and SafeBound but less than either CorrBound variant. Construction takes 2.35 to 98.06~s and is fastest on STATS and LDBC. The low construction cost makes periodic rebuilding a practical option for adapting the synopsis to data updates.

\paragraph{Stored statistics.} We measure the files required for inference, excluding base tables. On JOB-Light, \pb{} achieves a median ratio of 1.37 using 25.72 MB, compared with 1.39 and 140.34 MB for CorrBound-d. CorrBound-e improves the median to 1.07 but requires 584.08 MB, over 22 times the space of \pb{}.

\paragraph{Preprocessing.} Search takes 21.3\% of build time on STATS (0.50 of 2.35~s) and 3.4\% on JOB-Light (1.31 of 38.38~s). On STATS, merging identical profiles reduces the search input by 89.2\%, from 132,301 keys to 14,352 profiles. On IMDb, different statistics dominate construction. Filter summaries take 55.4\% of build time on JOB-Light (21.25~s). On unfiltered JOB-Join, grids and marginals take 70.0\% (68.68 of 98.06~s).

\paragraph{Group resolution.} In Figure~\ref{fig:width}, GM falls with every doubling of $K$ from 1 to 4,096 on all workloads. On JOB-Join, GM drops from 16.01 to 1.35 at $K=1{,}024$ and to 1.15 at 4,096, while storage grows from 23.28 to 57.96~MB over the last two doublings. The largest tested $K$ that fits 32~MB on all workloads is 1,024: at 2,048, JOB-Join needs 39.80~MB and LDBC 47.49~MB.

\paragraph{Grid representation.} Pair grids save space with little loss of accuracy. On JOB-Join at $K=256$, they cut storage from 19.06 to 2.69~MB while GM rises from 1.75 to 1.78. At $K=1{,}024$, full grids lower GM from 1.35 to 1.33 but require 49.94~MB.
\subsection{Error Growth with Join Size}\label{sec:join-size}
\begin{figure}[t]
\centering\includegraphics[width=.98\linewidth]{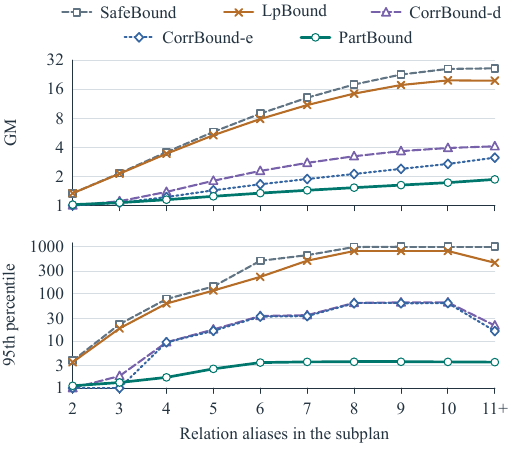}
\caption{JOB-Join error by join size. Both vertical axes are logarithmic. The last point pools 269 subplans with 11 to 14 aliases.}\label{fig:join-size}
\Description{The upper panel shows geometric means and the lower panel shows 95th percentiles. From two to ten aliases, the geometric mean increases from 1.02 to 1.72 for PartBound and from 1.34 to 19.76 for LpBound.}
\end{figure}

Figure~\ref{fig:join-size} groups the 9,565 unfiltered JOB-Join subplans by join size. From two to ten aliases, GM rises from 1.02 to 1.72 for \pb{} but from 1.34 to 19.76 for LpBound.

CorrBound-e is nearly exact on two-way joins and still has a slight advantage over \pb{} at three aliases (GM 1.066 versus 1.069). From four aliases onward, \pb{} has the lowest GM in every size group. At ten aliases, GM reaches 25.99 for SafeBound, 3.94 for CorrBound-d and 2.69 for CorrBound-e.

The upper tail separates the methods more sharply. Between six and ten aliases, the 95th percentile for CorrBound-e rises from 32.82 to 63.39, while that for \pb{} stays between 3.48 and 3.61. Error need not increase at every step: the 95th percentile for CorrBound-e falls to 16.18 in the last group, which draws from only eight parent queries.

The effect of key misalignment in Figure~\ref{fig:alignment} can accumulate across relations. Degree-sequence bounds allow frequent keys to align regardless of their identities. CorrBound-e preserves pairwise alignment, but pairwise information alone does not determine how matches combine across branches. \pb{} restricts matches on each join variable to keys in the same group.

\paragraph{Controlling for the parent query.} Large queries contribute more subplans and are the only ones that can contribute to the right end of the plot. We therefore restrict the comparison to the ten parent queries with ten-alias subplans. At each size we take the GM within each parent, then the GM across parents. From two to ten aliases the ratio rises from 1.02 to 1.80 for \pb{}, from 1.00 to 3.05 for CorrBound-e, and from 1.35 to 24.67 for LpBound. The difference persists when the same parents receive equal weight at both sizes.

\subsection{Query Performance in PostgreSQL}\label{sec:replay}
Subplan errors differ in their impact on query plans~\cite{flowloss}. We injected join estimates into PostgreSQL, retaining its base-table estimates. Table~\ref{tab:pg03} includes external estimation time. TrueCard supplies exact join sizes at zero cost. We replayed all 146 STATS and 70 JOB-Light queries and those with at most $10^9$ matches on JOB-Join (20 of 31) and LDBC (70 of 240).

Compared with native PostgreSQL, \pb{} reduces execution time on all four workloads and end-to-end time by 18.9\% to 55.0\% on three of them. On STATS and JOB-Light, \pb{} comes within 0.5\% of TrueCard's end-to-end time.

On LDBC, \pb{} had the lowest end-to-end time: 817.1~s versus 831.1~s for TrueCard and 2,018.8~s for LpBound. PostgreSQL matched TrueCard's physical plan on 61 of 70 queries with \pb{} but only 25 with LpBound. In one query, LpBound overestimated a two-way join by a factor of 34.9, whereas \pb{} estimated 428,301 rows against the true count of 428,291. With \pb{}, PostgreSQL performed this join early rather than deferring the filtered input to the final join. The largest intermediate join shrank from 944 million rows to 752 thousand, and query time fell from 308.81 to 7.07~s.

On JOB-Join, estimation cost outweighed execution savings. With \pb{}, PostgreSQL matched TrueCard's plan on 19 of 20 queries, compared with 11 using native estimates. Execution time fell from 291.1 to 267.8~s, within 0.14\% of TrueCard's. Estimating all 4,217 subplans took 59.1~s, bringing \pb{}'s total to 327.0~s versus 291.2~s for native PostgreSQL.

\begin{table}[t]
\caption{PostgreSQL 18 query times in seconds. Plan time includes cardinality estimation.}\label{tab:pg03}
\centering\small\setlength{\tabcolsep}{1pt}
\begin{tabular*}{\linewidth}{@{\extracolsep{\fill}}lrrrr@{}}\toprule
&\multicolumn{2}{c}{STATS}&\multicolumn{2}{c}{JOB-Light}\\
\cmidrule(lr){2-3}\cmidrule(lr){4-5}
Method & End-to-end & Exec. + plan & End-to-end & Exec. + plan\\\midrule
TrueCard & 2037.7 & 2037.7 + 0.065 & 671.1 & 671.1 + 0.020\\
PostgreSQL & 3418.0 & 3417.9 + 0.063 & 831.8 & 831.8 + 0.019\\
FactorJoin & 2152.0 & 2140.4 + 11.563 & 728.9 & 717.5 + 11.446\\
SafeBound & 2131.4 & 2119.5 + 11.872 & 710.3 & 708.4 + 1.918\\
LpBound & 2199.2 & 2102.4 + 96.780 & 700.0 & 685.1 + 14.932\\
CorrBound-d & 2215.1 & 2062.5 + 152.556 & 708.7 & 681.5 + 27.210\\
CorrBound-e & 2283.5 & 2123.9 + 159.621 & 721.1 & 676.7 + 44.480\\
\pb{} & 2043.2 & 2040.1 + 3.094 & 674.2 & 673.8 + 0.338\\
\midrule
&\multicolumn{2}{c}{JOB-Join}&\multicolumn{2}{c}{LDBC}\\
\cmidrule(lr){2-3}\cmidrule(lr){4-5}
Method & End-to-end & Exec. + plan & End-to-end & Exec. + plan\\\midrule
TrueCard & 267.6 & 267.5 + 0.099 & 831.1 & 831.0 + 0.017\\
PostgreSQL & 291.2 & 291.1 + 0.095 & 1814.6 & 1814.6 + 0.017\\
FactorJoin & 952.6 & 948.8 + 3.812 & 893.8 & 891.1 + 2.696\\
SafeBound & 317.6 & 287.3 + 30.305 & 1991.0 & 1989.3 + 1.711\\
LpBound & 404.5 & 286.1 + 118.423 & 2018.8 & 2003.4 + 15.339\\
CorrBound-d & 364.8 & 274.6 + 90.207 & 863.9 & 855.0 + 8.821\\
CorrBound-e & 356.6 & 266.0 + 90.553 & 869.8 & 858.8 + 11.034\\
\pb{} & 327.0 & 267.8 + 59.209 & 817.1 & 811.4 + 5.753\\
\bottomrule\end{tabular*}
\end{table}
\subsection{Effect of Partitioning}\label{sec:controls}
\begin{table}[t]
\caption{GM estimate-to-truth ratio at $K=1{,}024$. The top block uses LpBound inference and the bottom block uses \pb{} inference.}\label{tab:map}
\centering\small\setlength{\tabcolsep}{2pt}
\begin{tabular*}{\linewidth}{@{\extracolsep{\fill}}lrrrr@{}}\toprule
Method & STATS & JOB-Light & JOB-Join & LDBC\\\midrule
LpBound & 6.727 & 4.119 & 7.475 & 10.068\\
LpBound + Hash & 4.892 & 3.614 & 6.379 & 11.056\\
LpBound + Greedy & 2.590 & 1.932 & 1.959 & 5.127\\
\midrule
\pb{}-Hash & 6.148 & 5.221 & 7.198 & 6.266\\
Heavy + Range & 3.405 & 4.859 & 5.177 & 3.523\\
Size-matched & 4.387 & 5.205 & 7.006 & 4.722\\
Log-SSE & 1.534 & 2.312 & 2.841 & 1.719\\
Pairs & 1.288 & 1.777 & 1.488 & 1.438\\
\pb{} & 1.279 & 1.721 & 1.352 & 1.435\\
\bottomrule\end{tabular*}
\end{table}
Table~\ref{tab:map} shows that key assignment affects accuracy even with fixed inference rules and group sizes. All partitioned variants use $K=1{,}024$. We evaluate the subplans of Figure~\ref{fig:accuracy} and average hashing results over three seeds.

\paragraph{Key assignment.} With hashing, GM is 3.03 to 5.32 times that of \pb{}. Heavy + Range reserves half the groups for keys with the largest two-way join mass $\sum_{i<j}d_i(x)d_j(x)$ and splits the rest into equal-width identifier ranges. Its GM is 2.46 to 3.83 times that of \pb{}. Size-matched keeps all singleton keys and group sizes fixed but assigns other keys in identifier order. This raises JOB-Join GM from 1.352 to 7.006.

\paragraph{Split objective.} With search and inference fixed, replacing Log-SSE with our join-aware objective reduces GM by 16.5\% to 52.4\% across the four workloads. We compare three scores: Log-SSE, the squared error of log degree profiles; Pairs, the two-way score $C_2$ (Section~\ref{sec:partition-bounds}); and \pb{}'s $C_2+3C_3$ (Section~\ref{sec:objective}). Pairs improves on Log-SSE on every workload. Adding the peak term reduces GM by 9.1\% on JOB-Join and 0.24\% on LDBC. On JOB-Light it tightens 261 bounds, loosens 399, and cuts the 95th percentile from 6.59 to 5.73. Of nine weights from 0 to 16, $\lambda=16$ minimizes full-query GM on STATS at both $K=256$ and $1{,}024$. On JOB-Light, the best weights are 4 and 8, respectively. At $\lambda=3$, GM stays within 2.62\% of the minimum in all four settings.

\paragraph{Storage budgets.} Under each file-size cap (16, 32 and 64 MB), \pb{} has lower GM and 95th percentile than Hash, Heavy + Range and Log-SSE on all four workloads. We also cap \pb{} at each competitor's actual file size. On JOB-Join, for example, Heavy + Range uses 12.31 MB for 1,024 groups. With 512 groups in 9.29 MB, \pb{} reduces GM from 5.18 to 1.53 and the 95th percentile from 80.37 to 4.96. Both metrics improve in all 103 distinct matched comparisons, even when \pb{} uses fewer groups than its competitor.

\paragraph{Applying the partition to LpBound.} We partition only the variable shared by the most aliases, recompute norms per group and sum the bounds from LpBound's unchanged linear program. On JOB-Join, GM falls from 6.379 with hashing to 1.959 with our partition; on LDBC, hashing worsens GM while Greedy reduces it from 10.068 to 5.127. \pb{}-Hash has higher GM than LpBound + Hash on three workloads, but \pb{} has lower GM than LpBound + Greedy on all four.
\subsection{Quality of the Greedy Partition}\label{sec:search-quality}
The mean gap on sampled instances stays below 1.4\%, and the certified gap on the three complete domains is at most 3.87\% at $K=1{,}024$. We measure the relative gap $C(\widehat{\mathcal P})/C_K^*-1$ for $C=C_2+3C_3$, not the cardinality estimation error.

\begin{table}[t]
\caption{Relative objective gaps (\%). Top: exact gaps on 192 samples per budget. Bottom: certified upper bounds on the gaps for complete domains, rounded up.}\label{tab:greedy-gap}
\centering\small\setlength{\tabcolsep}{2pt}
\begin{tabular*}{\linewidth}{@{\extracolsep{\fill}}lrrrr@{}}\toprule
$K$ & Optimal & Mean & P95 & Max\\\midrule
2 & 161/192 & 0.396 & 2.985 & 10.535\\
3 & 118/192 & 1.380 & 7.122 & 18.097\\
4 & 113/192 & 0.696 & 3.379 & 7.588\\\midrule
Domain & Keys & $K=64$ & $K=256$ & $K=1024$\\\midrule
STATS user & 40,325 & 2.141 & 0.413 & 0.062\\
STATS post & 91,976 & 25.292 & 8.868 & 2.421\\
IMDb movie & 2,528,312 & 19.545 & 8.526 & 3.869\\\bottomrule
\end{tabular*}
\end{table}

\paragraph{Exact optima on samples.} From each of the three domains in Table~\ref{tab:greedy-gap}, we draw 64 samples of eight distinct degree profiles uniformly without replacement within each sample. We count each profile once, normalize the columns, and enumerate all partitions into $K$ groups exactly. Since refinement cannot increase the score, this also gives the minimum over at most $K$ groups.

Greedy finds the optimum in 161 of 192 cases at $K=2$ and 113 at $K=4$. The mean gap is below 0.7\% at both budgets. At $K=3$, enumerating the best attainable threshold tree shows that greedy choices account for 97.8\% of the mean gap (1.349 percentage points), while restricting splits to coordinate cuts accounts for just 0.030 percentage points. The largest observed gap is 18.1\% at $K=3$.

\paragraph{Complete domains.} We retain all key multiplicities. For greedy score $C_g$, the relative gap is at most $C_g/J-1$ by Section~\ref{sec:mixed}. We round up in units of $2^{-80}$. This bound decreases with $K$ on all three domains. For the 2.53 million IMDb movie keys, it falls from 19.545\% at $K=64$ to 3.869\% at $K=1{,}024$.

%% file: sections/07-related-work.tex
\section{Related Work}
\paragraph{Pessimistic cardinality estimation.} Worst-case join bounds use relation sizes~\cite{agm,nprr12}, functional dependencies~\cite{glvv12,gt17entropy}, or degree constraints~\cite{akn16fd,shannon}. UES~\cite{ues2021} uses upper bounds to choose join orders. SafeBound~\cite{safe} compresses degree sequences~\cite{dsb} and LpBound~\cite{lp} uses several of their norms~\cite{norm}; both capture skew but are invariant under key permutations. In \pb{}, moving a frequent key between groups can change the bound without changing the degree sequence.

\paragraph{Correlation statistics.} BayesCard~\cite{bayes} and FLAT~\cite{flat} model attribute dependencies to predict selectivities. Bi-star and caterpillar counts~\cite{amb,sid} capture how degrees at opposite ends of a relation co-occur, and CorrBound~\cite{corr} uses generalized inner products of degree vectors across relations, matching frequencies key by key for two columns. \pb{} instead matches groups and bounds each group's contribution using local statistics.

\paragraph{Histograms and partitioning.} Histograms allocate a fixed bucket budget to minimize approximation error~\cite{Poosala1996Improved,Jagadish1998Optimal}. Frequency ordering minimizes worst-case error for certain $t$-clique joins~\cite{hist93}, STHoles~\cite{Bruno2001STHoles} refines buckets from query feedback, and partition constraints~\cite{pc} bound degrees on parts of a relation. Dobra et al.~\cite{dobra2002streams} partition join domains across streams to reduce sketch variance.

Bound Sketch~\cite{pess,ceg} sums bounds over matching hash buckets, CertJoin~\cite{cert} isolates heavy keys and groups the rest by range, Color~\cite{color} groups graph vertices by degree or label, and FactorJoin~\cite{factor} refines shared bins to reduce frequency variance. \pb{} instead scores splits by the reduction in join bounds; the criteria differ even for a binary join, where proportional frequency vectors can have high variance yet no split improves their Cauchy--Schwarz bound.

%% file: sections/08-conclusion.tex
\section{Conclusion}
\pb{} guarantees an upper bound for any shared partition, but its tightness depends on which keys share a group. With singleton keys and group sizes fixed, reassigning the remaining keys in identifier order increased the geometric mean estimate-to-truth ratio by factors of 3.02 to 5.18 across four workloads. An open problem is how to allocate space between finer key partitions and joint statistics on filter attributes.

\section*{AI Usage Declaration}
The research motivation and greedy partitioning algorithm were developed by the authors. Generative AI tools assisted with implementation, proof development, experimental checks, and manuscript preparation, including the discussion of limitations.